\documentclass[journal]{IEEEtran}
\usepackage{amsmath,amssymb,amsfonts}
\usepackage{graphicx}
\usepackage{xcolor}
\newtheorem{theorem}{Theorem}
\newtheorem{lemma}{Lemma}
\newtheorem{assumption}{Assumption}
 \newtheorem{remark}{Remark}

\usepackage{booktabs}
\usepackage{array}
\usepackage{tabularx}
\newtheorem{definition}{Definition}[section]

\ifCLASSINFOpdf
\else
\fi
\begin{document}
%
\title{Adaptive Zone Barrier Lyapunov for USV Motion Constraint with Uncertain Control Gain}
%
%
%

\author{Xiaoling Liang, Xuanlin Chen, Dan Bao and Shuzhi Sam Ge,~\IEEEmembership{IEEE Fellow}
\thanks{Xiaoling Liang and Shuzhi Sam Ge are with the Department
of Electrical and Computer Engineering, National University of Singapore, 117583, Singapore.}
\thanks{Xuanlin Chen is with  the State Key Laboratory of Ocean Sensing, ZJU
Hangzhou Global Scientific and Technological Innovation Center,
Zhejiang University, Hangzhou, 311215, China, and also with Ocean
College, Zhejiang University, Zhoushan, 316021, China.}
 \thanks{Dan Bao is with the College of Electrical Engineering and Control Science, Nanjing Tech University, Nanjing, 316021, China. (Corresponding author email:baodan@njtech.edu.cn)}
}

\maketitle

\begin{abstract}
Uncertainty in vessel control direction poses significant challenges in maritime operations, particularly in dynamic positioning, towing, and offshore wind farm maintenance. 
Traditional control methods struggle to handle uncertainties in system states for maritime operations, unmodeled dynamics, and multi-body interactions. 
This study introduces an adaptive zone barrier Lyapunov control  approach to address these challenges by ensuring vessel stability within a predefined operational zone while allowing adaptive parameter adjustments to compensate for uncertainties. 
The zone barrier Lyapunov function (zBLF) is employed to enforce safe operational constraints, preventing excessive deviations, 
while an adaptive control law dynamically estimates and adjusts system parameters. 
The proposed approach is validated through simulations of unmanned surface vehicle station-keeping and trajectory tracking. 
Results demonstrate that adaptive zone barrier Lyapunov control maintains vessel stability and maneuverability even when control direction is uncertain, outperforming conventional Lyapunov-based methods in handling constraint and robust effects. 
This study highlights the effectiveness of integrating zone barrier Lyapunov control with adaptive mechanisms for vessel motion control, offering a robust framework for enhancing maritime safety and operational efficiency in offshore environments.
\end{abstract}


%
\IEEEpeerreviewmaketitle

\section{Introduction}
The USV (Unmanned Surface Vehicle)'s motion is crucial for maritime operations, particularly in scenarios involving dynamic positioning, autonomous navigation, and offshore wind farm maintenance \cite{dai2021zeroing}. However, there exist challenges where the control direction of a vessel becomes uncertain, leading to potential risks in navigation, maneuverability, and operational safety.
The issue of unknown control direction in ship motion can arise due to various factors \cite{larrazabal2016intelligent,do2009control}. Sensor limitations, such as inaccurate heading measurements from compasses, gyroscopes, or GNSS-based attitude determination systems, can contribute to uncertainties in direction control \cite{zheng2016path,zhao2020high}. 
Furthermore, disturbances from environmental forces including wind, waves, and currents may induce unpredictable vessel responses, complicating the control system’s ability to maintain a desired heading.
In multi-body interactions, such as vessel-to-floater maintenance, barge transportation, or towing operations, the coupled hydrodynamic effects between bodies introduce additional complexities. The relative motions between a vessel and a floating wind turbine or a transportation barge can obscure the vessel’s effective control direction, making traditional control strategies insufficient. Existing vessel control models often assume deterministic behavior, but real-world uncertainties demand more robust modeling and adaptive control approaches \cite{lv2019nonlinear,haddad2000robust}.

Control stability is a fundamental requirement in marine vessel operations, particularly in dynamic and uncertain environments such as offshore wind farm maintenance, towing operations, and transportation barge-floater interactions  \cite{li2023finite,xue2025machine}. One key challenge in vessel control is the uncertainty in control direction, which arises due to sensor inaccuracies, environmental disturbances, and multi-body hydrodynamic interactions \cite{chen2022trajectory}. Traditional Lyapunov-based control methods often assume globally stable equilibrium conditions, but real-world scenarios demand more flexible and adaptive approaches.
To address these challenges, zone Barrier Lyapunov Function (zBLF) provides a powerful framework for designing robust controllers under uncertain and constrained conditions \cite{liang2023zone}. Unlike conventional Lyapunov functions, which enforce global stability, zBLF allows for the definition of a bounded region in the state space where stability conditions are ensured \cite{liang2023nonlinear}. 
This is particularly useful for vessel control systems where exact asymptotic convergence to an equilibrium state is not always necessary, but maintaining stability within an acceptable operational zone is crucial.
The concept of zBLF is especially relevant in multi-body marine operations, where a vessel’s motion is influenced by coupled interactions with floating structures, such as wind turbines, barges, or platforms. These interactions introduce nonlinear disturbances and uncertainties, making traditional control approaches less effective. By employing zBLF, control laws can be designed to ensure that the USV remains within a desired operational region while accounting for system constraints and environmental perturbations.
Dynamic positioning (DP) and station-keeping under uncertain environmental conditions,
Towing and transportation operations, where the relative motion between a barge and a floater must be controlled within a safe zone \cite{liang2022dynamic}.
Crew transfer between vessels and floating wind turbines where motion constraints must be respected to ensure safe and stable docking \cite{ren2021offshore,micallef2021floating}.
This study aims to explore the application of zBLF in marine vessel control, focusing on improving predictability, robustness, and adaptability in scenarios where control direction uncertainty exists. By leveraging zBLF-based methodologies, we aim to develop a more reliable Fast Operability Model (FastOM) for vessel response prediction and real-time control advisories, ultimately enhancing the safety and efficiency of offshore operations \cite{huang2023immersive}.

Marine vessels operate in complex and dynamic environments, where accurate modeling of hydrodynamic forces, external disturbances, and system parameters is extremely challenging. Variations in payload, water current, wind forces, wave interactions, and actuator characteristics introduce significant parametric uncertainty and unmodeled dynamics \cite{gonzalez2021guidance}. As a result, adaptive control has emerged as a powerful and widely applied strategy in ship motion control and marine automation to achieve robustness and performance in the face of such uncertainties \cite{wu2023adaptive,alvaro2023novel}.
Initial applications of adaptive control to marine vessels focused on model reference adaptive control (MRAC) \cite{nguyen2018model,tao2025adaptive} and adaptive backstepping techniques for station-keeping and trajectory tracking \cite{witkowska2018adaptive}. These methods adjust controller parameters online in response to system deviations, effectively compensating for unknown inertial and damping properties in simplified 3-DOF or 6-DOF ship models \cite{chen2024bearing,Qin2024_TSMC_barriercritic_NZSG}.
Control barrier function (CBF) safety-critical formation control emphasizes distributed safety in multi-agent formations using CBFs and estimators. The system class and objectives differ from underactuated USV tracking with uncertain input gain, and the method is not designed to optimize actuation duty-cycle \cite{Chen2025RangeOnlySafetyCriticalFormation}.
Further adaptive barrier provides for uncertain systems, but it relying on LMI synthesis for the linear system \cite{Naseri2022LMIABGSMC}. Besides, CBF-based methods that require online optimization, can not avoiding feasibility and computational issues \cite{Najafi2022ABFTSMCQuadrotorFTC,Alattas2022BarrierNFTTracker}.
Moreover, adaptive control for systems with output constraints has evolved into a rich and practically motivated field \cite{kong2022adaptive, chen23adaptive, liu2021adaptive}.
The development of zone-aware adaptive controllers continues to push the boundaries of safe and high-performance control in uncertain and constrained environments.

A powerful framework to address the control direction uncertainty problem is the zBLF, which extends classical Lyapunov stability theory by allowing system states to remain within a bounded operational zone instead of requiring strict asymptotic convergence. This is particularly useful in vessel control, where absolute stability is often less critical than ensuring the vessel remains within a safe operational region.
However, in complex marine environments, predefined control laws may fail due to time-varying disturbances, parameter variations, or multi-body interactions. To address these issues, adaptive control is introduced in conjunction with zBLF to dynamically adjust the control parameters in real time. Adaptive control methods are particularly useful in scenarios where the system dynamics are partially unknown or exhibit non-stationary behavior. By integrating adaptive control with zBLF, the controller can
continuously update control parameters to compensate for disturbances and unknown dynamics,
ensure bounded stability in a predefined operational zone, even under changing environmental conditions,
and optimize vessel maneuverability and station-keeping performance, enhancing efficiency in offshore operations.
The key contributions of this study are as follows:  

(i) We develop a zoned barrier-Lyapunov-based constrained tracking controller that explicitly partitions the error space into a soft zone and a constraint-handling zone, and implements a gating policy to realize energy-aware intermittent control while preserving constraint admissibility. 
Distinct from the above learning-based safety-optimal or game-theoretic frameworks that typically pursue optimality and may incur nontrivial computational and tuning complexity \cite{Qin2024_TSMC_barriercritic_NZSG,Zhang2024_ISAT_safeoptimal_FTC}.

(ii) For the strict-feedback marine vessel dynamics with uncertain control gain, 
the integrated adaptive law enables online compensation of input-effectiveness variations,
resulting in robust performance beyond fixed-gain BLF designs and less conservative than purely robust tuning, while retaining a closed-form implementation free of online optimization
\cite{tee2009barrier,akbari2025optimized,wang2025safe,Sun2024_AIR_NSZNN_TVIK}.

(iii) We provide theorem-level results ensuring boundedness of all closed-loop signals and constraint satisfaction of the admissible set, and further substantiate the claimed benefits via fair and isolating comparisons, demonstrating significant reductions in actuation duty cycle and energy relative to always-on BLF baselines.

The paper organization is outlined as follows.
    Section~II formulates the dynamic-positioning problem, the 3-DOF vessel model, the uncertainty and unknown control direction assumptions. Section~III develops the proposed AZBLC design, including the zone-barrier construction, virtual control, and adaptive update. It provides the Lyapunov analysis and the main theorem guaranteeing set invariance, boundedness, and tracking under uncertain control direction.   It validates the proposed approach through the numerical simulations in Section~IV. Section~V  gives the  conclusion on this paper finally. 

\section{Problem Formulation and Preliminaries}
By leveraging adaptive control and zBLF, this study seeks to improve the reliability of vessel motion prediction and control, contributing to safer and more efficient offshore operations. The standard 3-DOF planar vessel dynamics can be represented in vector form as
\begin{equation}\label{overallmodel1}
 \left\{
\begin{aligned}
{\dot{\eta}} &= {R}(\varphi){\nu}, \\
{\dot{\nu}} &= {M}^{-1}_0(-{C}_0({\nu}){\nu} - {D}_0({\nu}){\nu} + {\delta_u}).
\end{aligned}
\right. 
\end{equation}
where \( {\eta} = [x, y, \varphi]^\top \) denotes the inertial position and heading, 
where $(x,y)$ is the position of $O_B$ expressed in $\{E\}$ and $\varphi$ is the heading angle.
The earth-fixed frame is denoted by $\{E\}$, where $x_E$ points to the east and $y_E$ is orthogonal in the horizontal plane in Fig.1. 
The body-fixed frame is denoted by $\{B\}$ and is attached to the USV at its center of mass,
$x_B$ points forward and $y_B$ points to the starboard side.
\( {\nu} = [u, \upsilon, r]^\top \) is the body-frame velocity vector,  where $u$ and $\upsilon$ are the surge and sway velocities expressed in $\{B\}$.
\( R(\varphi) \in \mathbb{R}^{3\times3} \) is the coordinate transformation matrix,
where 
\begin{equation}
R(\varphi)=
\begin{bmatrix}
\cos\varphi & -\sin\varphi & 0\\
\sin\varphi & \cos\varphi  & 0\\
0        & 0         & 1
\end{bmatrix}.
\end{equation}
\( M_0 \in \mathbb{R}^{3\times3} \) is the inertia matrix where
\begin{equation}
M_0=
\begin{bmatrix}
m_{11} & 0      & 0\\
0      & m_{22} &0\\
0      & 0 & m_{33}
\end{bmatrix}\succ 0,
\end{equation}
where $m_{11}=m-X_{\dot{u}}$, $m_{22}=m-Y_{\dot{\upsilon}}$, $m_{33}=I_z-N_{\dot{r}}$ represent the rigid-body plus added-mass terms. 
\( C_0({\nu}) \) represent Coriolis-centripetal where
\begin{equation}
C_0(\nu)=
\begin{bmatrix}
0 & 0 & -m_{22}\upsilon-m_{23}r\\
0 & 0 & m_{11}u\\
m_{22}\upsilon+m_{23}r & -m_{11}u & 0
\end{bmatrix},
\end{equation}
and \( D_0({\nu}) \) damping terms with
\begin{equation}
D_0(\nu)=
\begin{bmatrix}
d_{11} & 0      & 0\\
0      & d_{22} & d_{23}\\
0      & d_{32} & d_{33}
\end{bmatrix},
\end{equation}
where the damping coefficients  are given by
\begin{equation}
\begin{aligned}
d_{11} &= 0.7225 + 1.3274|u| + 5.8664u^{2},\\
d_{22} &= 0.8612 + 36.2823|\upsilon| + 0.805|r|,\\
d_{23} &= -0.1079 + 36.5|\upsilon|,\\
d_{32} &= -0.1052 - 5.0437|\upsilon| + 0.05|r|,\\
d_{33} &= 1.9 - 0.08|\upsilon| + 0.75|r|.
\end{aligned}
\end{equation}
Control input \( {\delta}_u = [{\delta}_{u1}, {\delta}_{u2}, {\delta}_{u3}]^\top \) denotes surge force, sway force and yaw moment.
In order to facilitate controller design, we rewrite the dynamics into a strict-feedback-like form by defining the inertial-frame velocity ${v}={R}(\varphi){\nu}$,
 then the kinematic and  kinetic are rewritten as
\[\left\{ {\begin{array}{*{20}{c}}
{\dot \eta  = g_1v }\\
{\dot v {\rm{ }} = \underbrace {{M^{ - 1}}( - C(\eta ,\dot{\eta } )v  - D(\eta ,\dot{\eta } )v )}_{{f_2}} + \underbrace {{M^{ - 1}}}_{{g_2}}{\delta _u}}
\end{array}} \right.\]
 where ${{{M}}}({\eta} )={M_{0}{{R}^{-1}}}(\varphi )$, ${{{D}}}({\eta ,\dot{\eta }})={D}_{0}({\nu}){{{R}^{-1}}}(\varphi )$, ${{{C}}}({\eta ,\dot{\eta }})=\left[ {C}_{0}({\nu})-{M_{0}{{R}^{-1}}}(\varphi ){\dot{R}}(\varphi ) \right]{{{R}^{-1}}}(\varphi )$,    $f_{2}=-M^{-1}Cv-M^{-1}Dv$. 
$g_1=I_{3}=[1,1,1]^\top$,
$g_2=M^{-1} = [g_{2,1}, g_{2,2}, g_{2,3}]^\top$ are the input-channel
effectiveness gains in the strict-feedback model.
The control input \( {\delta}_u \) is defined as before.
Let the reference trajectory be $\eta_r(t) := [\,x_r(t),\, y_r(t),\, \varphi_r(t)\,]^\top$.

 This research aims to develop an integrated adaptive control framework based on zBLF to enhance vessel control predictability and robustness in offshore environments. 
 The key objectives include developing adaptive zBLF-based control laws for vessels operating 
 that distinguishes between soft and hard motion constraints, enabling the system to operate safely within user-defined boundaries while minimizing unnecessary control effort in non-critical regions.
 Formulate an adaptive control scheme that compensates for unknown input gain.  
 Integrating parameter estimation to adjust control strategies dynamically. 

\begin{figure}[!t]
\centering{\includegraphics[width=\columnwidth]{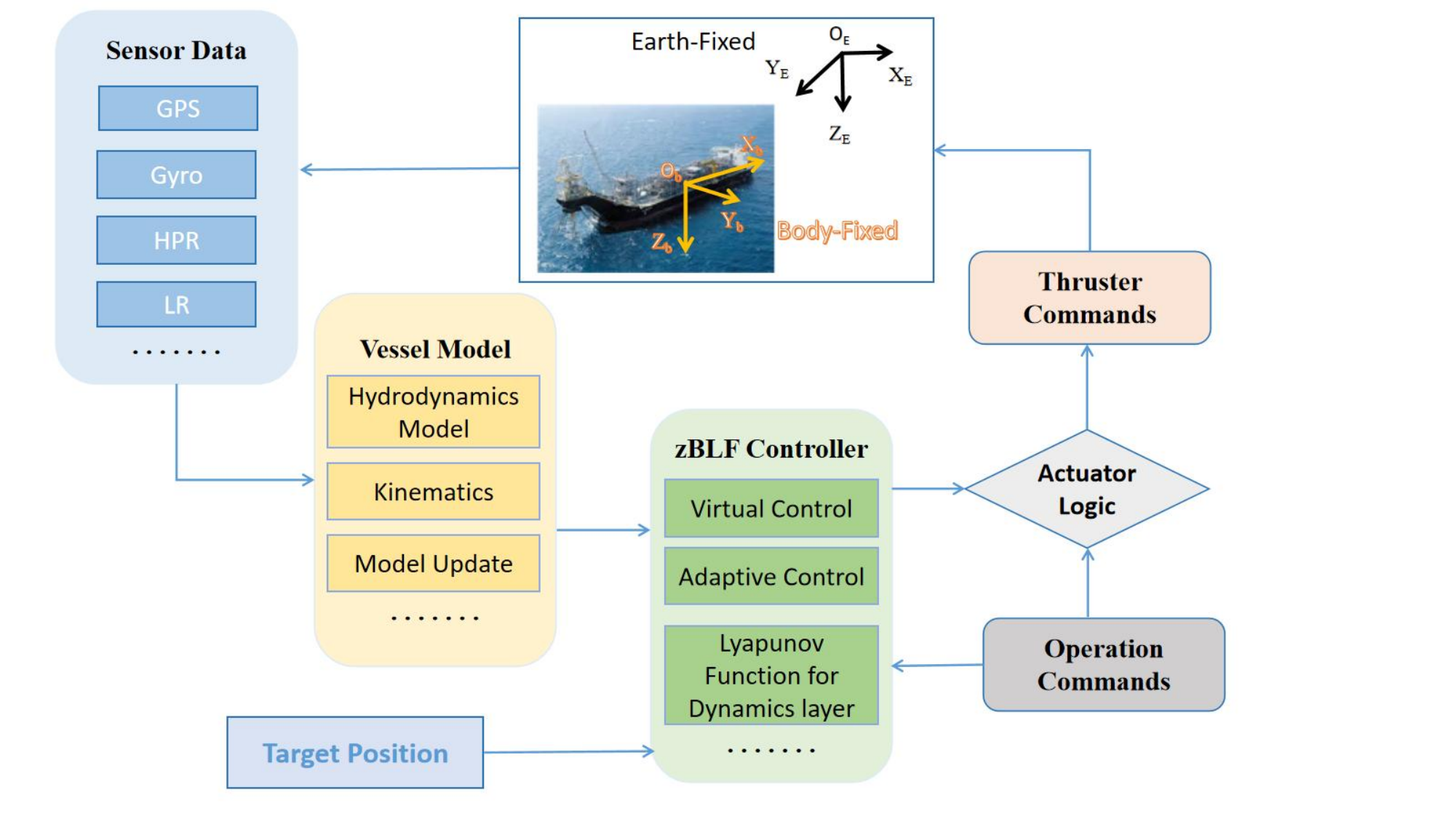}}
\caption{Strategy description}\label{sche}
\end{figure}

The control strategy demonstrates a synergy between data acquisition, vessel model update, 
and zBLF-based control in Fig. \ref{sche}. 
It enables accurate, stable, and constraint-satisfying vessel positioning under uncertainties, 
making it particularly suitable for offshore operations that demand resilience and energy-efficient control performance.

\begin{assumption}\label{as522}
The control gain functions $g_{i,j}$ satisfy $\min\{|g_{i,j}|\} \geq \rho^{*}\geq \rho_{\min} > 0$ for $i=1,2,j=1,2,3$
where $\rho^{*}$ is uncertain, while $\rho_{\min}$ is a
known positive constant. Note that $\rho_{\min}$ can be a conservative estimate for $\rho^{*}$. 
\end{assumption}

\begin{remark}
\label{rmk:rho_mismatch}
if $\rho_{\min}$ is chosen overly conservative lower bound  too small,
this case does not violate the assumption, but it increases conservativeness of the derived bounds and may degrade performance such as slower convergence and weaker disturbance rejection because the controller is effectively designed for a worst-case authority that is smaller than the actual one.
If the lower bound is optimistic, it losses of guaranteed invariance enven constraint satisfaction.
\end{remark}

\begin{assumption}\label{as521}
The desired trajectories are smooth and their derivatives are bounded by positive constants i.e. $| y_{r,i}| \leq A_{0,i} \leq k_{c_{1,i}}, 
\mid \dot{y}_{r,i} \mid \leq Y_{1,i},\mid \ddot{y}_{r,i} \mid \leq Y_{2,i}, i=1,2,3$. 
\end{assumption}

When the vehicle operates within a predefined speed or turn-rate envelope, the state remains in a compact region.
For many 3-DOF USV models, major uncertainties arise from unknown  hydrodynamic coefficients.
These uncertainties enter the dynamics through known functional structures. 
Such dynamics can be rearranged into an linear-in-parameters (LIP) regressor form with unknown constant coefficients.
The adaptive law is designed to compensate the parametric part.
Besides,
while marine effects vary with loading and sea state, they are often slowly varying compared to the control update rate. Their variation can be treated as bounded perturbations or piecewise-constant parameters over short intervals.
To avoid implying an exact equality, Assumption 3 is given in the following widely used form.
\begin{assumption}\label{as523}
For each channel $i\in\{1,2,3\}$,
the uncertain nonlinear term $f_{2,i}$ in
$f_2 = -M^{-1}C v - M^{-1}D v$ admits the linearly parameterized form
\begin{equation}\label{eq:LP}
  f_{2,i}(t) \;=\; \vartheta_{2,i}^\top \psi_{2,i}\left(\eta_i\right),
\end{equation}
where:
(i) $\vartheta_{2,i}$ is a unknown but constant parameter vector
 with a known bound $\|\vartheta_{2,i}\|\le \vartheta_{M,i}$;
(ii) $\psi_{2,i}$ is a known and measurable regressor.
\end{assumption}
\begin{remark}\label{f2}
The uncertain dynamics can be expressed as a known set of basis functions multiplied by unknown but constant coefficients.
For marine craft, this is reasonable when the hydrodynamic model structure is known.
The dominant uncertainty can be described by a finite set of unknown coefficients multiplying known functions of velocity state and the unmodeled part is bounded.
\end{remark}

\begin{definition}
Suppose that $x \in \Omega_z$, where $\Omega_z$ is a compact set. 
Define sets $\Omega_{c_z} \subset \Omega_z$ and $\Omega_z^0$ as
\begin{align}
\Omega_{c_z} &\triangleq \{ x \mid \|x\| < c_z \}, \\
\Omega_z^0 &\triangleq \Omega_z - \Omega_{c_z},
\end{align}
where constant $c_z > 0$ and ``$-$'' is used to denote the complement of set $B$ in set $A$ as 
\[
A - B \triangleq \{ x \mid x \in A, \; x \notin B \}.
\]
\end{definition}
The following lemma shows the compactness of set $\Omega_z^0$, which is useful to reconstruct the compact domain of neural network approximation later.

\begin{lemma}
Set $\Omega_z^0$ is a compact set.
\end{lemma}

\begin{IEEEproof}
Please refer to \cite{ryan1991universal,mudgett2003adaptive}.
\end{IEEEproof}

\section{Output Constraint Design}
This section develops the outer-loop output-constraint mechanism by shaping the tracking error through zBLF.
Specifically, define the admissible  set induced by the barrier boundary $k_{b_{1,i}}$ as
\begin{equation}
\Omega_{e_{1,i}}\triangleq\{\,e_{1,i}\in\mathbb{R}\mid |e_{1,i}|<k_{b_{1,i}}\,\}.
\end{equation}
Within $\Omega_{e_{1,i}}$, an inner set is introduced as the soft zone
\begin{equation}
\Omega^{c}_{e_{1,i}} \triangleq \{\,e_{1,i}\in\mathbb{R}\mid |e_{1,i}|<c_{e_{1,i}}\,\},\qquad 0<c_{e_{1,i}}<k_{b_{1,i}},
\end{equation}
and the remaining part is the constraint-handling zone
\begin{equation}
\Omega^{o}_{e_{1,i}}\triangleq \Omega_{e_{1,i}}-\Omega^{c}_{e_{1,i}}
=\{\,e_{1,i}\in\mathbb{R}\mid c_{e_{1,i}}\le |e_{1,i}|<k_{b_{1,i}}\,\}.
\end{equation}
Step 1: Denote $e_{1}=\eta-y_r$ and $e_{2}={v}-\alpha_{\eta}$, where $\alpha_{\eta}$ is a stabilizing function to be designed. 
Choose Lyapunov function candidate as:

\begin{align}\label{zBLFdefinition}
V_{1,i}=\frac{1}{2} \ln \frac{k_{b_{1,i}}^2\textbf{exp}({-a_{1,i}})}{k_{b_{1,i}}^2-e_{1,i}^2}+\frac{\chi_{i} \rho^*}{2} \Gamma_{1,i}^{-1} \tilde{\Theta}_{1,i}^2
\end{align}
where $k_{b_{1,i}}=k_{c_{1,i}}-A_{0,i}, \chi_i$, $a_{1,i}$ and $\Gamma_{1,i}$ are positive constants, and $\tilde{\Theta}_{1,i}=\hat{\Theta}_{1,i}-\Theta_{1,i}$ is the estimation error, with $\Theta_{1,i}$ as an unknown positive parameter and $\hat{\Theta}_{1,i}$ its estimate. The parameter $a_{1,i}$ is the soft constraint related parameter and $b_{1,i}$ is the hard constraint, which depend on the design requirements.

\begin{remark}
The softened bound is set as $k_{b_{1,i}}=k_{c_{1,i}}-A_{0,i}$, where $k_{c_{1,i}}$ comes from operational limits and $A_{0,i}$ is a safety margin.
The shaping parameter $a_{1,i}$ only changes the potential offset but not the singularity at $|e_{1,i}|=k_{b_{1,i}}$.
A sufficient “never-touch” design is
$\displaystyle \kappa_{1,i}>\bar c/k_{b_{1,i}}^{2}$,
which guarantees $|e_{1,i}(t)|<k_{b_{1,i}}$ for all $t$.
In implementation, guard divisions by clamping
$|e_{1,i}|\le k_{b_{1,i}}-\varepsilon$ with a small $\epsilon>0$ to avoid
$\left(k_{b_{1,i}}^2-e_{1,i}^2\right)^{-1}$ blow-up.
\end{remark}

\begin{remark}\label{BLF}
Eq. \eqref{zBLFdefinition} is of BLF-form barrier term, what is fundamentally different from a traditional BLF framework is the zone-dependent control activation. 
In particular, when $a_{1,i}=0$, the logarithmic barrier reduces to the classical BLF
\begin{equation}
V^{\mathrm{BLF}}_{1,i}(e_{1,i})=\frac{1}{2}\ln\!\left(\frac{k_{b_{1,i}}^{2}}{k_{b_{1,i}}^{2}-e_{1,i}^{2}}\right).
\end{equation}
The key clarification is that the zone feature is not created by the BLF formula itself, but by the nested-set partition and the zone-dependent gating policy.
The shaping parameter $a_{1,i}$ adjusts the potential offset of the BLF-form term, whereas the soft-zone threshold is explicitly determined by $c_{e_{1,i}}$ and the hard barrier boundary is given by $k_{b_{1,i}}$. 
The conventional BLF baseline is always active, whereas the proposed method enforces constraints with zone-aware intermittent actuation, leading to the demonstrated energy reduction.
The control action is then gated based on this partition: when $e_{1,i}\in\Omega^{c}_{e_{1,i}}$ in soft zone, we set the corrective term $\delta u_i=0$ to avoid unnecessary actuation; when $e_{1,i}\in\Omega^{o}_{e_{1,i}}$ in constraint-handling zone, the adaptive stabilizing control is activated to drive $e_{1,i}$ away from the hard boundary $|e_{1,i}|=k_{b_{1,i}}$ while preserving constraint satisfaction.
\end{remark}

The derivative of $V_{1,i}$ is given by
$$
\dot{V}_{1,i}=\frac{e_{1,i}}{k_{b_{1,i}}^2-e_{1,i}^2}\left(-\dot{y}_{r,i}+ e_{2,i}+ \alpha_{\eta,i}\right)+\chi_{i}\rho^* \Gamma_{1,i}^{-1} \tilde{\Theta}_{1,i} \dot{\hat{\Theta}}_{1,i}
$$

Based on completion of squares, we have that
\begin{equation}
\frac{-e_{1,i}\dot{y}_{r,i}}{k_{b_{1,i}}^2 - e_{1,i}^2} 
\leq 
\frac{\chi_i \rho^* e_{1,i}^2}{(k_{b_{1,i}}^2 - e_{1,i}^2)^2}
\Theta_{1,i} \Psi_{1,i}
+ \frac{1}{4\chi_i}
\end{equation}
where $\Theta_{1,i}:=\frac{1}{\rho^*}$ and
$\Psi_{1,i}:=\left(\dot{y}_{r,i}\right)^2$.

Then it can be shown that
\begin{align}
\dot{V}_{1,i} \leq &\frac{\chi_{i}\rho^* e_{1,i}^2}{\left(k_{b_{1,i}}^2-e_{1,i}^2\right)^2} \Theta_{1,i} \Psi_{1,i}+\frac{ e_{1,i} \alpha_{\eta,i}}{k_{b_{1,i}}^2-e_{1,i}^2}\notag\\
&+\frac{ e_{1,i} e_{2,i}}{k_{b_{1,i}}^2-e_{1,i}^2}+\chi_{i}\rho^* \Gamma_{1,i}^{-1} \tilde{\Theta}_{1,i} \dot{\hat{\Theta}}_{1,i}+\frac{1}{4 \chi_{i}}
\end{align}

Design stabilizing function and adaptation law as follows:
\begin{align}
\alpha_{\eta,i} & =-\left(\frac{\chi_i}{k_{b_{1,i}}^2-e_{1,i}^2} \hat{\Theta}_{1,i} \Psi_{1,i}+\kappa_{1,i}\left(k_{b_{1,i}}^2-e_{1,i}^2\right)\right) e_{1,i} \label{alpha} \\
\dot{\hat{\Theta}}_{1,i} & =\frac{e_{1,i}^2}{\left(k_{b_{1,i}}^2-e_{1,i}^2\right)^2} \Gamma_{1,i} \Psi_{1,i}-\sigma \hat{\Theta}_{1,i}, \quad \hat{\Theta}_{1,i}(0) \geq 0 \label{eqtheta1}
\end{align}
where $\sigma$ is the modification gain in the adaptive law.

It can be shown that
$$
\begin{aligned}
\dot{V}_{1,i} \leq & -\kappa_{1,i}  e_{1,i}^2+\frac{\chi_{i}\rho^* e_{1,i}^2}{\left(k_{b_{1,i}}^2-e_{1,i}^2\right)^2} \Theta_{1,i} \Psi_{1,i}+\frac{1}{4 \chi_{i}}\\
&-\frac{\chi_i  e_{1,i}^2}{\left(k_{b_{1,i}}^2-e_{1,i}^2\right)^2} \hat{\Theta}_{1,i} \Psi_{1,i}+\frac{ e_{1,i} e_{2,i}}{k_{b_{1,i}}^2-e_{1,i}^2} \\
& +\chi_{i}\rho^* \tilde{\Theta}_{1,i}\left(\frac{e_{1,i}^2}{\left(k_{b_{1,i}}^2-e_{1,i}^2\right)^2} \Psi_{1,i}-\Gamma_{1,i}^{-1} \sigma \hat{\Theta}_{1,i}\right)
\end{aligned}
$$

From (\ref{eqtheta1}), we know that $\hat{\Theta}_{1,i} \geq 0$. 
Therefore, it is clear that the following inequalities holds:

\begin{align}
-\frac{\chi_i g_{1,i}  e_{1,i}^2}{\left(k_{b_{1,i}}^2-e_{1,i}^2\right)^2} \hat{\Theta}_{1,i} \Psi_{1,i} \leq-\frac{\chi_{i}\rho^* e_{1,i}^2}{\left(k_{b_{1,i}}^2-e_{1,i}^2\right)^2} \hat{\Theta}_{1,i} \Psi_{1,i}
\end{align}

As a result, it is easy to obtain that
$$
\begin{aligned}
\dot{V}_{1,i} \leq & -\kappa_{1,i}  e_{1,i}^2-\frac{\chi_{i}\rho^* e_{1,i}^2}{\left(k_{b_{1,i}}^2-e_{1,i}^2\right)^2} \tilde{\Theta}_{1,i} \Psi_{1,i}\notag\\&
+\chi_{i}\rho^* \tilde{\Theta}_{1,i}\left(\frac{e_{1,i}^2}{\left(k_{b_{1,i}}^2-e_{1,i}^2\right)^2} \Psi_{1,i}-\Gamma_{1,i}^{-1} \sigma \hat{\Theta}_{1,i}\right) \\
& +\frac{ e_{1,i} e_{2,i}}{k_{b_{1,i}}^2-e_{1,i}^2}+\frac{1}{4 \chi_{i}} \\
\leq & -\kappa_{1,i}  e_{1,i}^2+\frac{ e_{1,i} e_{2,i}}{k_{b_{1,i}}^2-e_{1,i}^2}-\frac{\chi_{i}\rho^* \sigma}{2} \Gamma_{1,i}^{-1} \tilde{\Theta}_{1,i}^2+\varepsilon_{1,i}
\end{aligned}
$$
where
$$
\varepsilon_{1,i}=\frac{1}{4 \chi_{i}}+\frac{\chi_{i}\rho^* \sigma}{2} \Gamma_{1,i}^{-1} \Theta_{1,i}^2
$$

Step 2:
Choose a Lyapunov function candidate as follows:

$$
V_{2,i}=\frac{1}{2} e_{2,i}^2+\frac{\chi_{i}\rho^*}{2} \tilde{\Theta}_{2,i}^T \Gamma_{2,i}^{-1} \tilde{\Theta}_{2,i}
$$
where $\Gamma_{2,i}>0$ is a diagonal matrix, $\hat{\Theta}_{2,i}$ is the estimate of $\Theta_{2,i}$. The derivative of $V_{2,i}$ along the closed loop trajectories satisfies
\begin{align}\label{V2i}
\dot{V}_{2,i} \leq & e_{2,i}\left(\vartheta^T_{2,i} \psi_{2,i}- \frac{\partial \alpha_{\eta,i}}{\partial \eta_{i}} v_{i}-w_{1,i}\right) \notag\\& +e_{2,i} g_{2,i}\delta_{u,i}+\chi_{i}\rho^* \tilde{\Theta}_{2,i}^T \Gamma_{2,i}^{-1} \dot{\hat{\Theta}}_{2,i}
\end{align}
where $w_{1,i} =
 \frac{\partial \alpha_{\eta,i}}{\partial \hat{\Theta}_{1,i}} \left(\frac{e^2_{1,i}}{k_{b_{1,i}}^2-e_{1,i}^2}\Gamma_{1,i} \Psi_{1,i}-\sigma\dot{\hat{\Theta}}_{1,i}\right)+ \frac{\partial \alpha_{\eta,i}}{\partial y_{r,i}} \dot{y}_{r,i} 
+\frac{\partial \alpha_{\eta,i}}{\partial \dot{y}_{r,i}} \ddot{y}_{r,i} $.

Using completion of squares, the following inequalities can be shown to hold:
$$
\begin{gathered}
\vartheta^T_{2,i}\psi_{2,i}e_{2,i} \leq \chi_{i} e_{2,i}^2\left\|\psi_{2,i}\right\|^2 \vartheta^2_{2,i}+\frac{1}{4 \chi_{i}} \\
w_{1,i} e_{2,i} \leq \chi_{i} e_{2,i}^2 w_{1,i}^2 +\frac{1}{4 \chi_{i}} \\
- \frac{\partial \alpha_{\eta,i}}{\partial \eta_{i}}  v_{2,i} e_{2,i} \leq \chi_{i} e_{2,i}^2\left( 
-\frac{\partial \alpha_{\eta,i}}{\partial \eta_{i}}  v_{2,i}\right)^2
+\frac{1}{4 \chi_{i}}
\end{gathered}
$$
where $\Theta_{2,i}=\left[\frac{\vartheta^2_{2,i}}{\rho^*}, \frac{1}{\rho^*}, \frac{1}{\rho^*}\right]^T$ and
$$
\Psi_{2,i}=\left[\left\|\psi_{2,i}\right\|^2,\left( 
-\frac{\partial \alpha_{\eta,i}}{\partial \eta_{i}}  v_{2,i}\right)^2, w_{1,i}^2\right]^T
$$
Substituting the above inequalities into (\ref{V2i}) yields
\begin{align}\label{V2i2}
\dot{V}_{2,i} \leq  &\chi_{i}\rho^* \Theta_{2,i}^T \Psi_{2,i} e_{2,i}^2+e_{2,i}g_{2,i}\delta_{u,i}\notag\\&  +\chi_{i}\rho^* \tilde{\Theta}_{2,i}^T \Gamma_{2,i}^{-1} \dot{\hat{\Theta}}_{2,i}+\frac{3}{4 \chi_{i}}
\end{align}

Design the stabilizing function, control and adaptation laws as
\begin{align}
\delta_{u_i} & =-\left(\chi_i \hat{\Theta}_{2,i}^T \Psi_{2,i}+\kappa_{2,i}\right) e_{2,i} ,\quad   e_{1,i}\in \Omega^o_{e_{1,i}}  \label{deltau}\\
\dot{\hat{\Theta}}_{2,i} & =\Gamma_{2,i} \Psi_{2,i} e_{2,i}^2-\sigma \hat{\Theta}_{2,i}, \quad \hat{\Theta}_{2,i}(0) \geq 0
\label{Theta}
\end{align}
 Otherwise, $\delta_{u_i}=0$.
From (\ref{Theta}), we know that $\hat{\Theta}_{2,i} \geq 0$, and from Assumption \ref{as522}, we know that $g_{2,i}>\rho_{\min}>0$. 
\begin{remark}
The regressor $\Psi_{2,i}$ collects  model terms (e.g., $\|\psi_{2,i}\|^2$), 
 coupling from the time-varying virtual control $\alpha_{\eta,i}$ (e.g., $(\frac{\partial\alpha_{\eta,i}}{\partial \eta_i }v_{2,i})^2$),
and  bounded approximation terms $w_{1,i}^2$.
The $\sigma$–modification in $\dot{\hat\Theta}_{\!2,i}$ prevents parameter drift under perturbations and finite excitation.
A practical rule is to pick small $\sigma>0$ and weight uncertain channels more in $\Gamma_{2,i}$.
Projection on $\hat\Theta_{\!2,i}$ can be added without breaking Lyapunov arguments.
\end{remark}

Therefore, (\ref{V2i2}) together with (\ref{deltau})-(\ref{Theta}) can be rewritten as

$$
\begin{aligned}
\dot{V}_{2,i} \leq & -\kappa_{2,i} g_{2,i}e_{2,i}^2-\chi_{i}\rho^* \tilde{\Theta}_{2,i}^T \Psi_{2,i} e_{2,i}^2 \\
& +\chi_{i}\rho^* \tilde{\Theta}_{2,i}^T\left(\Psi_{2,i} e_{2,i}^2-\sigma \Gamma_{2,i}^{-1} \hat{\Theta}_{2,i}\right)+\frac{3}{4 \chi_{i}}
\end{aligned}
$$

In the final step of backstepping, construct the Lyapunov function candidate $V^*$
\begin{align}
V^*=&\sum\limits_{j = 1}^3\frac{1}{2} \ln\frac{k_{b_{1,j}}^2\textbf{exp}({-a_{1,j}})}{k_{b_{1,j}}^2-e_{1,j}^2}\notag\\&+\sum_{j=1}^3\frac{1}{2} e_{2,j}^2+\sum_{i=1}^2\sum_{j=1}^3\frac{\chi_{i}\rho^*}{2} \tilde{\Theta}_{i,j}^T \Gamma_{i,j}^{-1} \tilde{\Theta}_{i,j}
\end{align}
The derivative of $V^*$ yields
\begin{align}
\label{Vstar}
\dot{V}^* \leq-\sum_{i=1}^2\sum_{j=1}^3 \kappa_{i,j} g_{i,j} e_{i,j}^2-\frac{\chi_{i}\rho^* \sigma}{2} \sum_{i=1}^2\sum_{j=1}^3 \tilde{\Theta}_{i,j}^T \Gamma_{i,j}^{-1} \tilde{\Theta}_{i,j}+\varepsilon
\end{align}
where the constant $\varepsilon$ is given by:
$$
\begin{aligned}
\varepsilon & =\frac{3}{\chi_i}+\frac{\chi_{i}\rho^* \sigma}{2} \sum_{i=1}^2\sum_{j=1}^3\Theta_{i,j}^T \Gamma_{i,j}^{-1} \Theta_{i,j}
\end{aligned}
$$

Based on the fact that $g_{i,j} \geq \rho^* \geq \rho_{\text {min }}$, we can rewrite (\ref{Vstar}) into
$$
\dot{V}^* \leq-\rho^* \sum_{i=1}^2\sum_{j=1}^3 \kappa_{i,j} e_{i,j}^2-\frac{\chi_{i}\rho^* \sigma}{2} \sum_{i=1}^2\sum_{j=1}^3 \tilde{\Theta}_{i,j}^T \Gamma_{i,j}^{-1} \tilde{\Theta}_{i,j}+\rho^* \bar{c}
$$
where the constant $\bar{c}$ is computable:
\begin{align}\label{barc}
\bar{c} & :=\frac{3}{ \chi_{i} \rho_{\min}}+\frac{\chi_i \sigma}{2} \sum_{i=1}^2\sum_{j=1}^3\lambda_{\max }\left(\Gamma_{i,j}^{-1}\right) \bar{\Theta}_{i,j}^2 \\
\bar{\Theta}_{1,i} & :=\frac{1}{\rho_{\min}}, \quad \bar{\Theta}_{2,i}:=\frac{\sqrt{\vartheta^4_{M,i}+2}}{\rho_{\min}} ,||\vartheta_{2,i}|| \leq\vartheta_{M,i}
\end{align}
where $\bar{\Theta}_{1,i}$ and $\bar{\Theta}_{2,i}$ are  are the threshold for ${\Theta}_{1,i}$ and ${\Theta}_{2,i}$.

The sufficient condition for 
$\dot{V}^*\leq 0$ is 
\begin{align}\label{eij}
  \left|e_{i,j}(t)\right| \geq \sqrt{\frac{\bar{c}}{k_{b_{1,i}}}}  
\end{align}
\begin{align}\label{thetaij}
 \tilde{\Theta}_{i,j}^T \Gamma_{i,j}^{-1} \tilde{\Theta}_{i,j} \geq \frac{2\bar{c}}{\chi_i\sigma}   
\end{align}

The boundnesses of the states are addressed in the following Theorem.
\begin{theorem}
For a closed-loop system, (\ref{overallmodel1}),  (\ref{alpha}), (\ref{eqtheta1}), (\ref{deltau}) and (\ref{Theta}) under Assumption \ref{as522}-\ref{as523},
For given constraints $k_{c_{i,j}} > 0$, $i = 1, \ldots, n-1$, denote the following scalar constants:
  $k_{b_{1,j}} = {k_{c_{1,j}}-A_{0,j}}$  
with
\begin{align}
    D_{e_{1,j}} &= k_{b_{{1,j}}} \sqrt{1 - e^{-2 {V}^*}},  \\
    D_{\hat{\Theta}_{i,j}} &= \bar{\Theta}_{i,j}+\sqrt{\frac{2 {V}^*}{\lambda_{\min}(\Gamma^{-1}_{i,j}) \chi_i \rho_{\min}}}. 
\end{align}

Under the proposed zone-BLF control law, the closed-loop system is guaranteed to satisfy the following properties.

(i) The signals $e_i(t)$, $\hat{\Theta}_{i,j}(t)$ remain in the compact sets $\Omega_e$, and $\Omega_{\hat{\theta}}$. Denote the following sets 
$$
\Omega_e = \left\{ e_{i,j} \in \mathbb{R}: |e_{1,j}| \leq D_{e_{1,j}}, |e_{2,j}| \leq \sqrt{2 {V}^*} ,\right\} 
$$
$$
\Omega_{\hat{\Theta}} = \left\{ \hat{\Theta}_{i,j} \in \mathbb{R} : |\hat{\Theta}_i| \leq D_{\hat{\Theta}_i},i=1,2,j=1,2,3  \right\} 
$$

(ii) The output are never violated, i.e. the output $\eta_i(t) \in \mathbb{R}^3$ stays within the compact constraint set 
$$
\Omega_{\eta} = \left\{ \eta_{i} \in \mathbb{R}^3 : |\eta_i| \leq D_{e_{1,j}}+ A_{0,j}<k_{c_{1,i}}\right\}
$$

(iii) All closed-loop signals are bounded.

(iv) The tracking error $e_{1,j}(t)$ stays within the set $|e_{1,j}|\leq \sqrt{\frac{\bar{c}}{\kappa_{1,j}}}$.

\end{theorem}

\begin{IEEEproof}
The closed-loop system governed by the proposed zone-BLF control law is proven to satisfy the following properties:
\begin{itemize}
\item[(i)] Firstly, we have that $\dot{V}_n \leq 0$ whenever the conditions (\ref{eij}) and (\ref{thetaij}) are true, with $\bar{c}$ defined in (\ref{barc}). Due to the fact that $\sqrt{\bar{c}/\kappa_{1,j}} < k_{b_{1,j}}$, and by virtue of $|e_{1,i}(t)| \leq D_{e_{1,i}} + k_{b_{1,i}}$, $e_{i,j}$ remains in the compact set $\Omega_e$.
Since $\hat{\Theta}_{i,j}^{\top} \Gamma^{-1}_{i,j} \hat{\Theta}_{i,j} \leq \frac{2{V}^*}{\chi_i\rho^*}$, it follows that $\|\hat{\Theta}_{i,j}\| \leq \bar{\Theta}_{i,j}^* + \sqrt{ \frac{2 {V}^*}{\lambda_{\min}(\Gamma^{-1}) \chi_i\rho^*} }$, such that $\hat{\Theta}_i(t)$ remains in the compact set $\Omega_{\hat{\Theta}}$.

    \item[(ii)] It is straightforward to show, from $\eta_i=e_{1,i}+y_{r,i}, \mid e_{1,i}\mid < k_{b_{1,i}} \text{and} \mid y_{r,i} \mid \leq A_{0,i}$ that $\mid \eta_i \mid \leq k_{b_{1,i}}+A_{0,i} = k_{c_{1,i}}$.
    
    \item[(iii)] We know that the error signals $e_{i,j}(t)$ and $\tilde{\Theta}_{i,j}(t)$, for $i = 1,2,j=1,2,3$, are bounded. Since ${\Theta}_{i,j}$ are constants, we have that ${\hat{\Theta}}_{i,j}(t)$ are bounded. The boundedness of $e_{1,j}(t)$ and the reference trajectory $y_{r,j}(t)$ imply that the state $e_{1,j}(t)$ is bounded. Together with the fact that $\dot{y}_{r,j}(t)$ is bounded from Assumption \ref{as521}, it is clear that $\alpha_{\eta,i}$ is bounded from (\ref{alpha}). This leads to the boundedness of $v_{2,i}$. We can further conclude that  $\delta_{u_i}$ is bounded. Hence, all closed-loop signals are bounded.

\item[(iv)]  Due to the fact that ${V}^*<0$, we can conclude that the output tracking  $e_{1,j}(t)$ stays within the set $|e_{1,j}|\leq \sqrt{\frac{\bar{c}}{\kappa_{1,j}}}$.  
\end{itemize}
\end{IEEEproof}

\begin{remark}
Choose the hard boundary $k_{c_{1,i}}$ from operational
  limits and a safety margin $A_{0,i}$, the barrier radius is
  \(
    k_{b_{1,i}} \triangleq k_{c_{1,i}} - A_{0,i}.
  \)
  From the Lyapunov analysis, the outer-loop tracking error satisfies
  $|e_{1,i}(t)| \;\le\; \sqrt{\frac{\bar c}{\kappa_{1,i}}}, \forall t,$
so a sufficient design condition for never touching the barrier is
$\kappa_{1,i} \;>\; \frac{\bar c}{k_{b_{1,i}}^2}\,.$
Stabilizing gains $\kappa_{1,i}$ depends on outer loop position shaping and
  $\kappa_{2,i}$ depends on inner loop velocity damping.
$\chi_i$ is Lyapunov weighting,  $\Gamma_{1,i},\Gamma_{2,i}$ are adaptation rates, and the leakage $\sigma$ is chosen to prevent drift.
  These constants enter the Lyapunov bound constant $\bar c$.
Actuator gain lower bound $\rho_{\min}>0$ ensures $g_i\ge \rho_{\min}$
  in the inner-loop channel.
  The constant $\bar c$ is explicitly computable from ($\chi_i,\Gamma_{1,i},\Gamma_{2,i},\sigma$),
bounds on uncertainties, and $\rho_{\min}$ given in the analysis.
\end{remark}

\begin{remark}\label{event}
Event-triggered control reduces the update frequency by updating the control only when an event condition is met \cite{Qin2025_EAAI_observer_FTC_eventtriggered,Qin2025_EAAI_RL_secure_tracking_eventtriggered, Wang2024AdaptivePIETC}, whereas the proposed zBLF zoning introduces a state-space partition that deliberately deactivates corrective actuation inside a prescribed soft zone and activates it only in the constraint-handling zone to achieve energy-aware intermittent actuation while preserving constraint admissibility.
\end{remark}

\begin{table*}[t]
\centering
\caption{Pseudocode of AZBLC (Offline Setup and Online Control Loop)}
\label{tab:azblc}
\renewcommand{\arraystretch}{1.2}
\begin{tabularx}{\textwidth}{r|l|X|X}
\hline
\textbf{Step} & \textbf{Phase} & \textbf{Pseudocode} & \textbf{Description} \\
\hline
1 & Offline & Input hard bounds $k_{c_{1,i}}$, safety margins $A_{0,i}$, lower bound $\rho_{\min}>0$ & Initialize system constraints and safe margins \\
2 & Offline & $k_{b_{1,i}} \gets k_{c_{1,i}}-A_{0,i}$ & Compute softened constraint bound \\
3 & Offline & Select $\chi_i,\sigma,\Gamma_{1,i},\Gamma_{2,i},\kappa_{1,i},\kappa_{2,i}$ & Choose adaptation rates, leakage terms, and controller gains \\
4 & Offline & Initialize $\hat\Theta_{1,i}(0)\ge0,\ \hat\Theta_{2,i}(0)\ge0$ & Set parameter estimates and initial states \\
\hline
5 & Online & Read $\eta=[x,y,\varphi]^T,\ \nu=[u,\upsilon,r]^T,\ \eta_r$ & Obtain vessel states and reference \\
6 & Online & $e_{1} \gets \eta-\eta_r$, $e_{2} \gets v-\alpha_\eta$ & Define position and velocity errors \\
7 & Online & If $|e_{1,i}|<c_{e_{1,i}}$ then ``soft zone'', else ``constraint zone'' & Zone logic (energy saving vs. active control) \\
8 & Online & Construct zBLF $V_{1,i}$ & Barrier Lyapunov function for position error \\
9 & Online & $\alpha_{\eta,i} \gets -\Big(\frac{\chi_i}{k_{b_{1,i}}^2-e_{1,i}^2}\hat\Theta_{1,i}\Psi_{1,i}+\kappa_{1,i}(k_{b_{1,i}}^2-e_{1,i}^2)\Big)e_{1,i}$ & Virtual control for kinematic layer \\
10 & Online & $\dot{\hat\Theta}_{1,i} \gets \frac{e_{1,i}^2}{(k_{b_{1,i}}^2-e_{1,i}^2)^2}\Gamma_{1,i}\Psi_{1,i}-\sigma\hat\Theta_{1,i}$ & Adaptive law for outer layer \\
11 & Online & Construct $V_{2,i}=\frac12 e_{2,i}^2 + \frac{\chi_i\rho^*}{2}\tilde\Theta_{2,i}^T\Gamma_{2,i}^{-1}\tilde\Theta_{2,i}$ & Lyapunov function for dynamics layer \\
12 & Online & Form $\Psi_{2,i}=[\|\psi_{2,i}\|^2, (\frac{\partial\alpha_{\eta,i}}{\partial \eta_i} v_{2,i})^2, w_{1,i}^2]^T$ & Regression vector for adaptive law \\
13 & Online & If ``constraint zone'': $\delta u_i \gets -(\chi_i \hat\Theta_{2,i}^T\Psi_{2,i}+\kappa_{2,i})e_{2,i}$ & Apply control in constraint zone \\
14 & Online & If ``soft zone'': $\delta u_i \gets 0$ & No control action in soft zone \\
15 & Online & $\dot{\hat\Theta}_{2,i} \gets \Gamma_{2,i}\Psi_{2,i} e_{2,i}^2 - \sigma \hat\Theta_{2,i}$ & Adaptive law for inner layer \\
16 & Online & $[\delta_{u1},\delta_{u2},\delta_{u3}]^T \gets \delta u$ & Compute final control input \\
17 & Online & Ensure $|\eta_i|\le k_{c_{1,i}}$ and monitor $|e_{1,i}|\le \sqrt{\bar c/\kappa_{1,i}}$ & Constraint satisfaction check \\
18 & Online & Repeat next sampling period & Loop execution \\
\hline
\end{tabularx}
\end{table*}

\begin{remark}
The model  can be extended to multi-input, deeper backstepping, and matched disturbance.
Consider the $m$-input, $n$-layer strict-feedback system
\begin{align}
\dot x_i &= f_i(\bar x_i) + G_i(\bar x_i)\, x_{i+1},\qquad i=1,\dots,n-1, \\
\dot x_n &= f_n(\bar x_n) + G_n(\bar x_n)\, u + d(\bar x_n,t), \\
y &= C\,x_1 ,
\end{align}
where $x_i\in\mathbb{R}^{q_i}$, $\bar x_i:=[x_1,\dots,x_i]$, $u\in\mathbb{R}^{m}$, $G_i(\cdot)$ are smooth matrices, $C$ selects the regulated outputs, and $d(\cdot,t)$ is a matched disturbance (enters through the input channel).
Assume each input channel has an unknown but strictly positive effectiveness lower bound, i.e.\ there exists
$\rho_{\min}=\operatorname{diag}(\rho_{\min,1},\dots,\rho_{\min,m})\succ0$ such that
\[
z^\top\!G_n^\mathrm{s}(\bar x_n)\,z \;\ge\; z^\top \rho_{\min}\,z,\quad \forall z\in\mathbb{R}^{m},
\]
with $G_n^\mathrm{s}:=\tfrac12(G_n+G_n^\top)$.
Then the AZBLC design generalizes as follows:

(a) \emph{Outer layer (zone-BLF):} construct a separable zone-BLF on $e_1:=y-y_r$,
$V_1(e_1)=\sum_j \tfrac12\ln\!\frac{k_{b1,j}^2 e^{-a_{1,j}}}{k_{b1,j}^2-e_{1,j}^2}$,
and choose $\alpha_1$ (virtual control) with diagonal gains $\kappa_{1}=\operatorname{diag}(\kappa_{1,j})$
and adaptive terms as in the main text.
This preserves the “never-touch” sufficiency $\kappa_{1,j}>\bar c/k_{b_{1,j}}^2$ channel-wise.

(b) \emph{Recursive inner layers:} for $i=2,\dots,n$, define $e_i:=x_i-\alpha_{i-1}$ and use quadratic Lyapunov terms
$V_i=\tfrac12\|e_i\|^2 + \tfrac{\chi_i\rho^\ast}{2}\tilde\Theta_i^\top \Gamma_i^{-1}\tilde\Theta_i$.
Design $\alpha_i$ and $\dot{\hat\Theta}_i$ exactly as in the 2-layer case, with regressors collecting model terms,
$\partial\alpha_{i-1}/\partial x_{i-1}$ couplings, and bounded exogenous parts.
$\sigma$-modification keeps $\hat\Theta_i$ bounded without requiring PE.

(c) \emph{Disturbance handling:} the matched disturbance $d(\cdot,t)$ is absorbed in the regressors.
Its known bound contributes to the computable constant $\bar c$; the ultimate bounds and the
$\kappa_{1,j}>\bar c/k_{b1,j}^2$ condition remain unchanged.

(d) \emph{Multi-input mapping:} let $G_n(\bar x_n)=\operatorname{diag}(g_{n,1},\dots,g_{n,m})$ (or full column rank).
Use diagonal (or block-diagonal) $\kappa_{2}$ and $\Gamma_{2}$ to decouple channels in the Lyapunov analysis.
Channel-wise lower bounds $\rho_{\min,k}$ enter $\bar c$ and all error/parameter bounds identically to the single-input case.

\emph{Mapping to the vessel model:}
set $n=2$, $x_1=\eta$, $x_2=v$, $u=\delta _u$,
$G_2(\bar x_2)=M^{-1}(\eta)$, and $y=Cx_1$ with $C=I_3$.
Then the proposed AZBLC in the main text is the $n=2$ instance of the above construction.
\end{remark}

\section{Simulation}
\begin{figure}[!t]
\centering{\includegraphics[width=0.8\columnwidth]{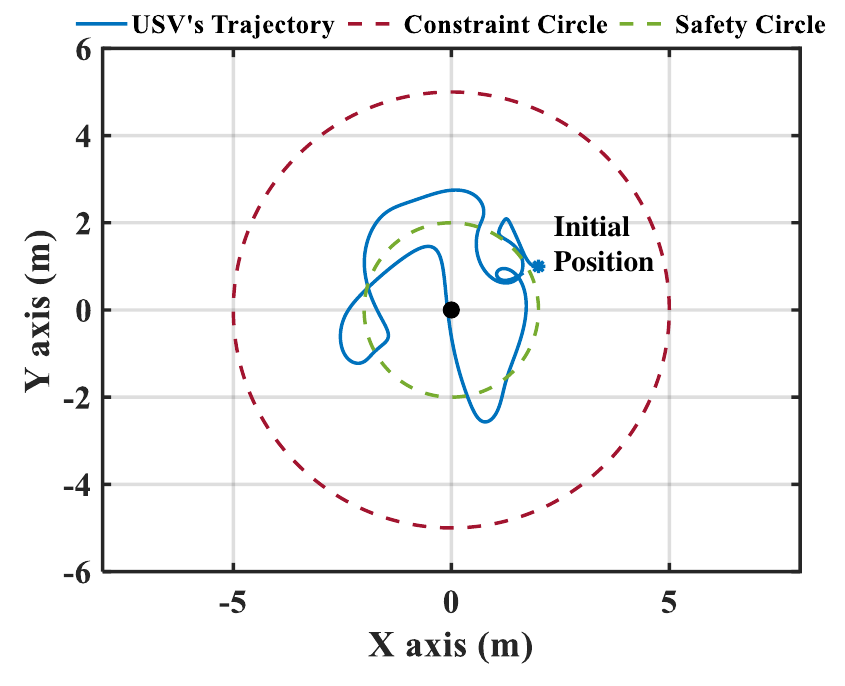}}
\caption{Trajectory response of the USV under the proposed zone-based constrained control}\label{zblf}
\end{figure}

\begin{figure}[!t]
\centering{\includegraphics[width=0.8\columnwidth]{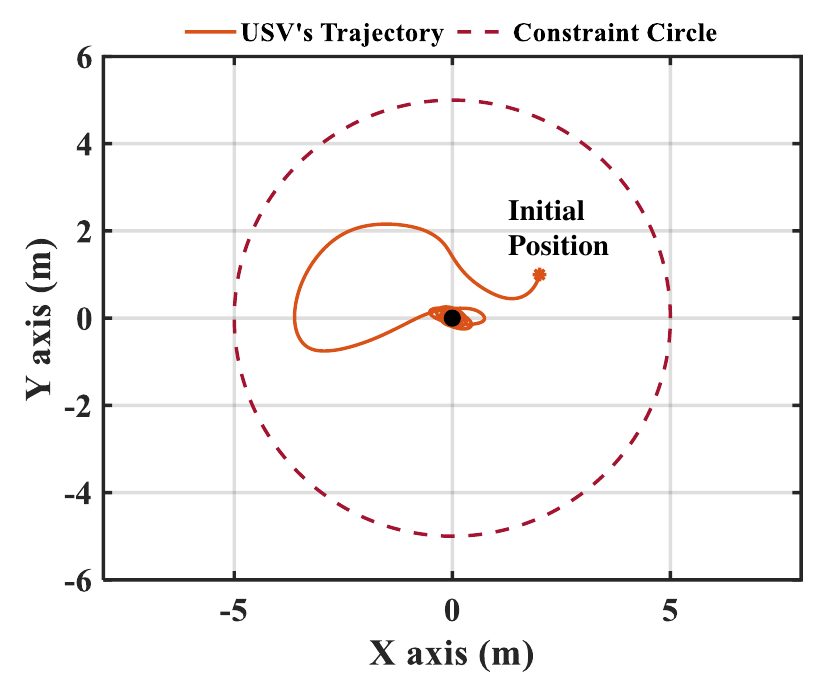}}
\caption{Trajectory response of the USV under the conventional BLF control method}\label{blf}
\end{figure}

\begin{figure}[!t]
\centering{\includegraphics[width=0.8\columnwidth]{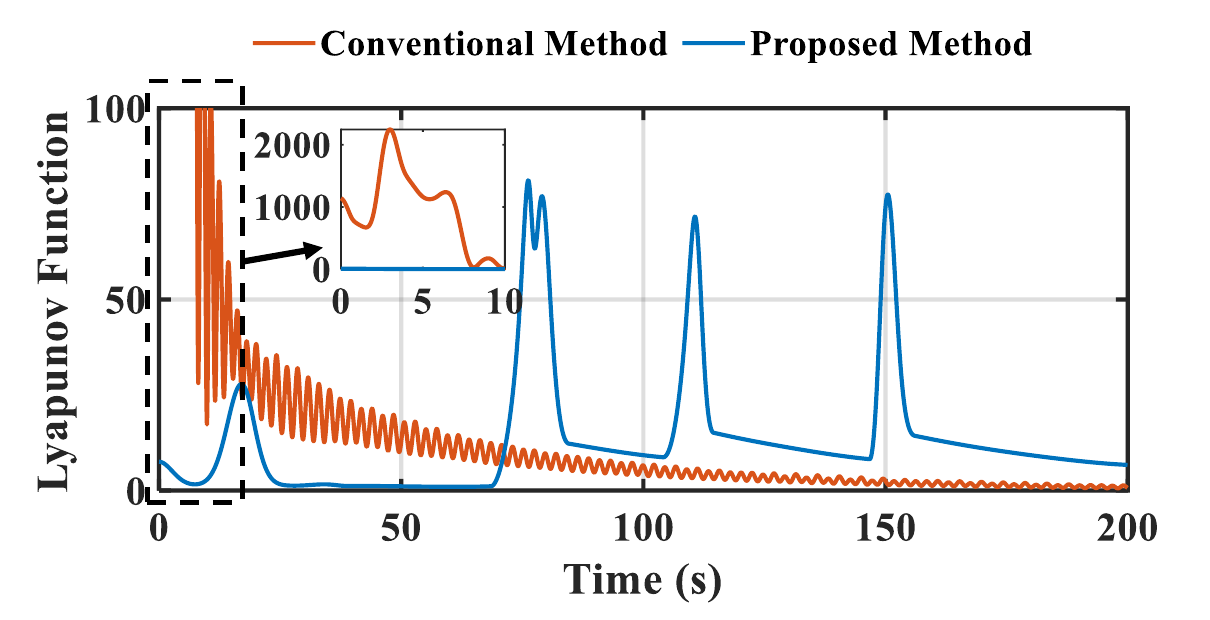}}
\caption{Lyapunov function comparison between the proposed and conventional control methods}\label{15}
\end{figure}

\begin{figure}[!t]
\centering{\includegraphics[width=0.8\columnwidth]{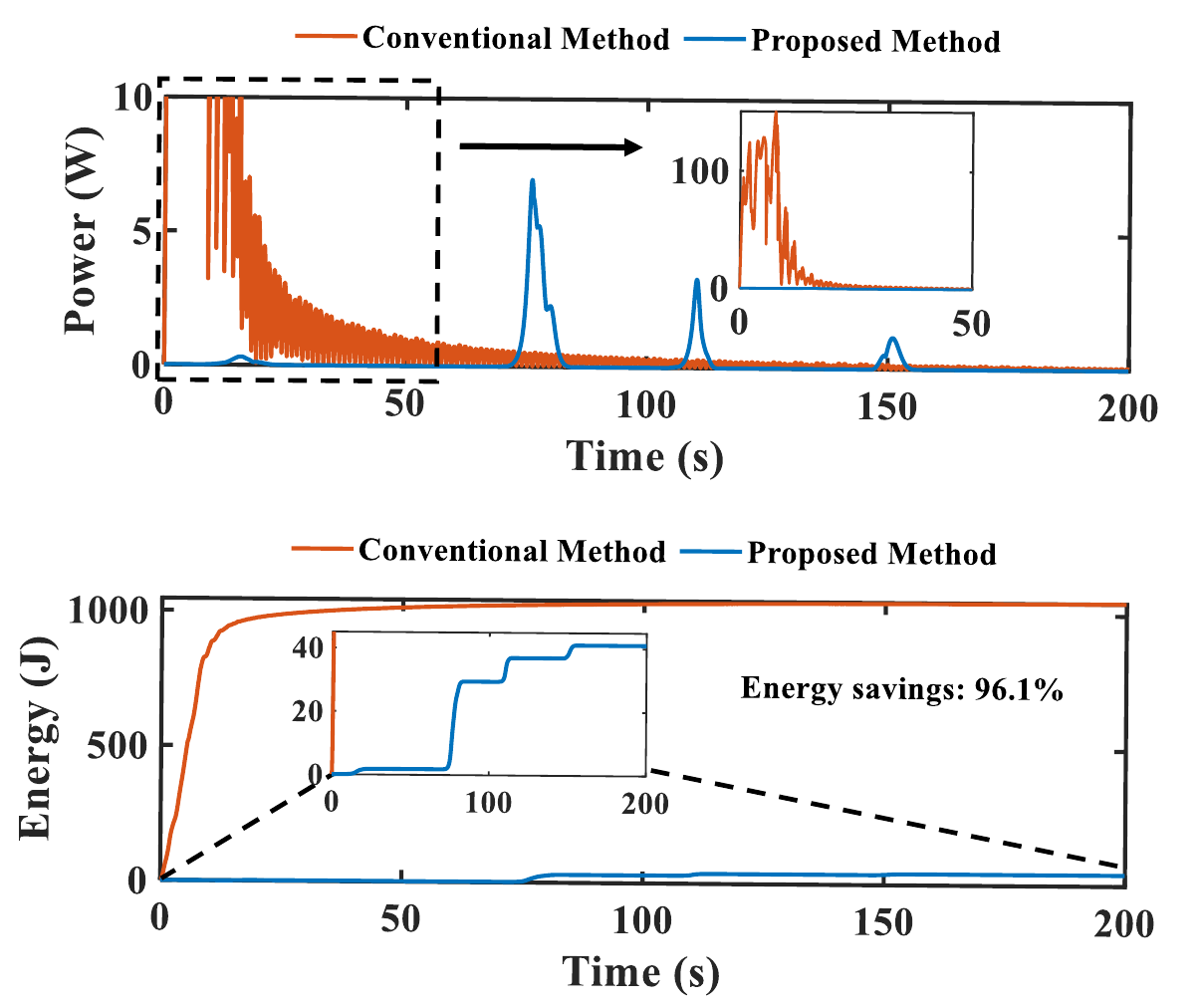}}
\caption{Comparison of power and energy consumption}\label{Energy}
\end{figure}

\begin{figure}[!t]
\centering{\includegraphics[width=1\columnwidth]{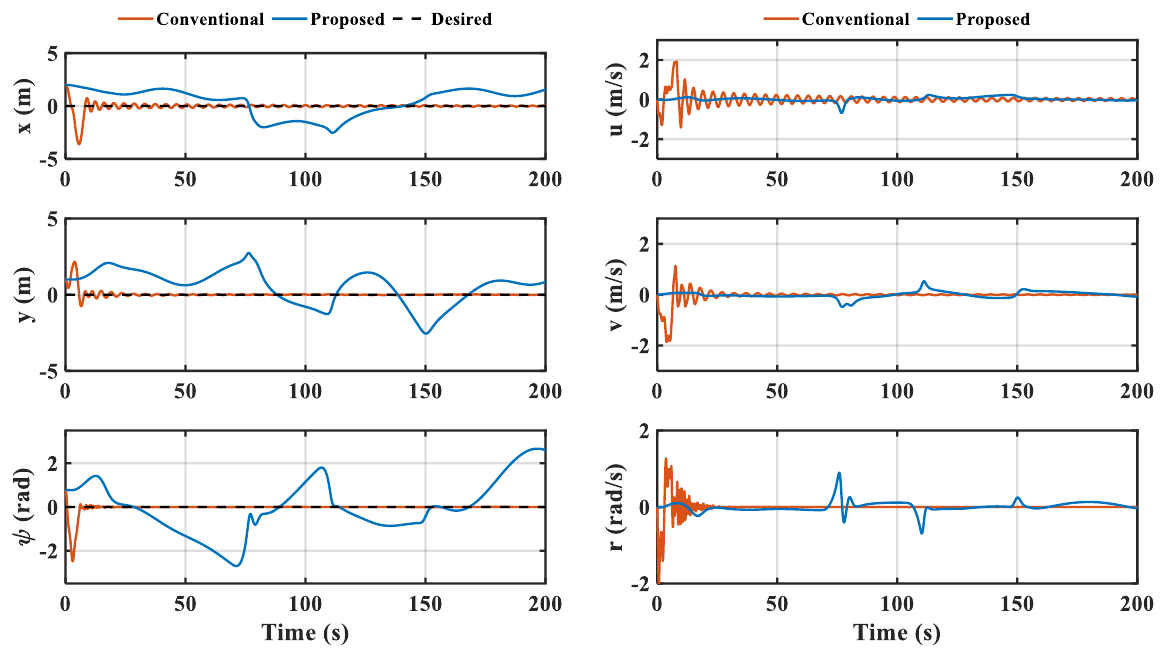}}
\caption{The position and velocity performance  comparisons with respect to time}\label{DPpos}
\end{figure}

\begin{figure}[!t]
\centering{\includegraphics[width=0.6\columnwidth]{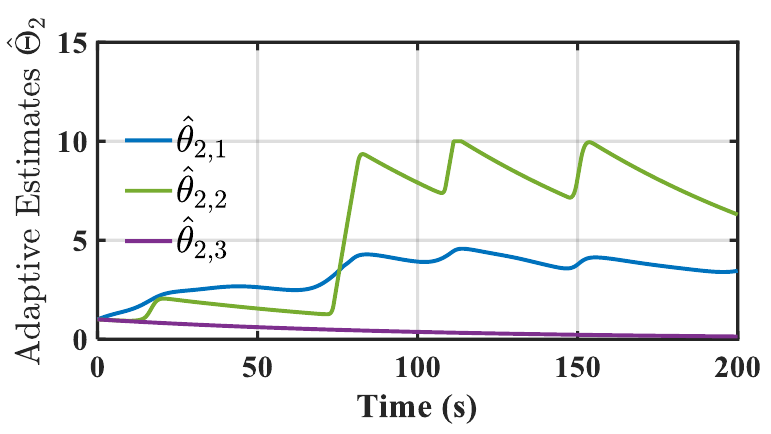}}
\caption{The time evolution of adaptive gains}\label{DPadaptive}
\end{figure}

\begin{figure}[!t]
\centering{\includegraphics[width=0.8\columnwidth]{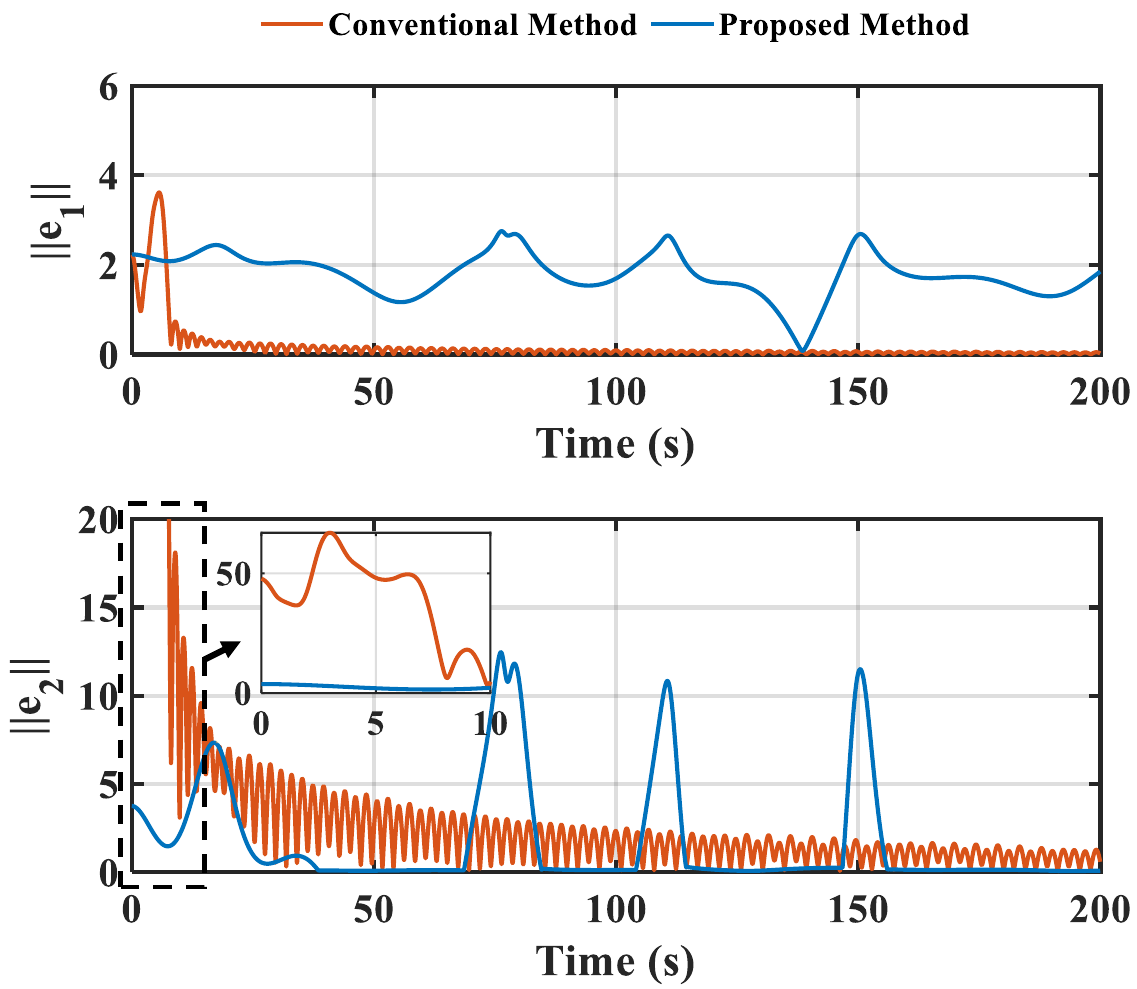}}
\caption{Comparison of tracking errors}\label{Error}
\end{figure}

\begin{figure}[!t]
\centering{\includegraphics[width=0.8\columnwidth]{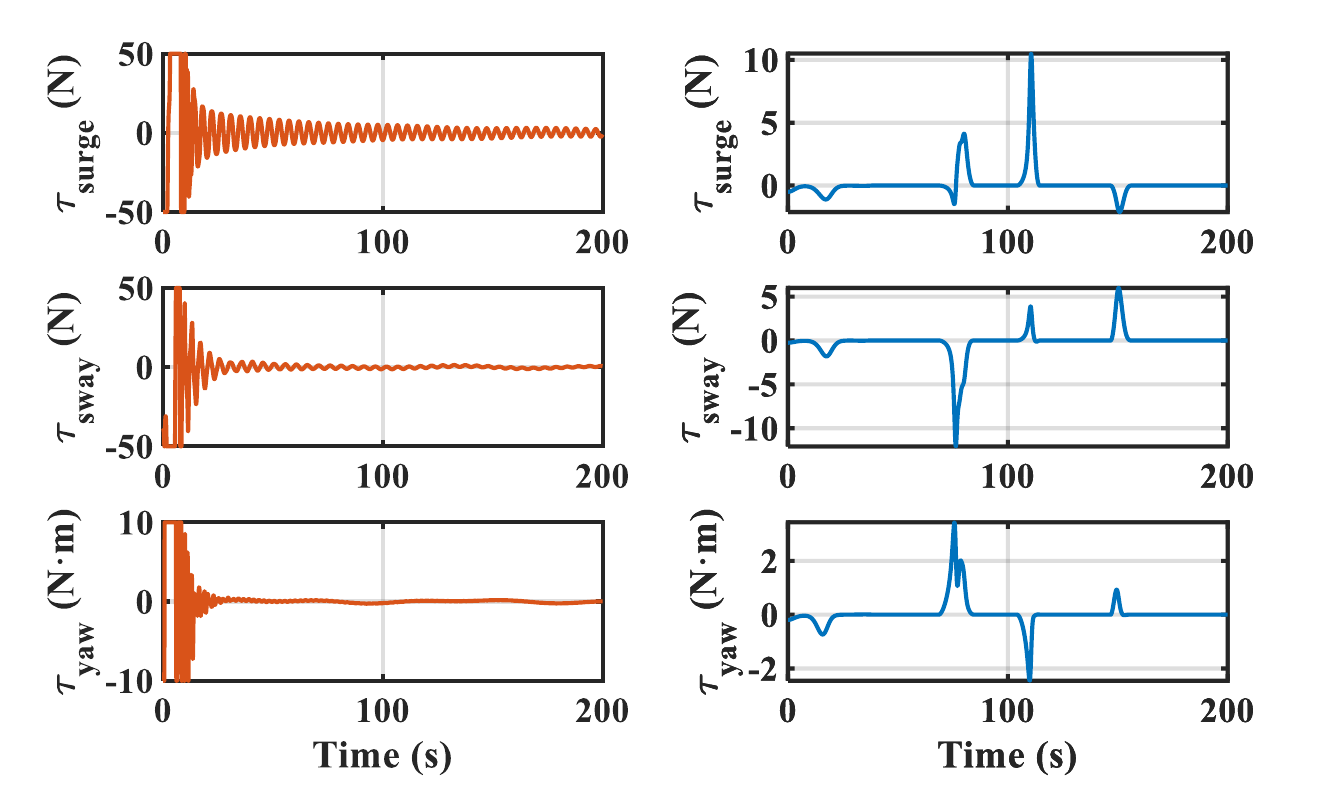}}
\caption{Control input comparison in surge, sway, and yaw directions.}\label{input}
\end{figure}

In the simulation, a representative application scenario in offshore engineering is considered to demonstrate the DP operation. The control objective is to ensure the vessel remains within a predefined safe operational zone. Specifically, when the vessel operates within a soft constraint region, no control input is required. However, once the vessel approaches or enters the critical working area, the actuators are activated to provide the necessary thrust to maintain the desired position and ensure safe operation.
The simulations were executed with the following configuration: Intel Core Ultra 7 165H @ 1.40\,GHz featuring 16 cores, 22 logical processors, and 16\,GB RAM. 
The software stack is Matlab R2025a version.
Fixed-step forward Euler update is used in the simulation.
Simulation time is 200s. Time step is 0.02s.
The mass and inertia matrix parameters of USV are set as $m_{11} = 25.8 \text{ kg}$ (surge mass plus added mass), $m_{22} = 33.8 \text{ kg}$ (sway mass plus added mass), and $m_{33} = 2.76 \text{ kg}\cdot\text{m}^2$. The initial states of USV is set as $ [2, 1, \pi/4; 0, 0, 0]$.
Environmental disturbances are injected in the surge--sway--yaw channels.
Specifically, we use the following multi-frequency disturbance model $d(t)=[d_u(t),\,d_v(t),\,d_r(t)]^\top$ with
\begin{equation}
\begin{aligned}
d_u(t) &= 0.3\sin(0.1t)+0.2\sin(0.05t+1.0),\\
d_v(t) &= 0.5\sin(0.08t+0.5)+0.3\sin(0.12t+0.8),\\
d_r(t) &= 0.15\sin(0.07t+1.2)+0.1\sin(0.15t).
\end{aligned}
\end{equation}

\subsection{Comparative simulations with BLF baseline}
The controller parameters in surge motion were carefully tuned with the constraint parameter $k_{c,1} = 8$, the safety margin $A_{0,1} = 3$, and consequently the barrier parameter $k_{b,1} = k_{c,1} - A_{0,1} = 5$, the same conditions are set in the sway motion. 
Select the physical output constraint $k_{c_{1,i}}$ from mission safety requirements.
Choose the reserved margin $A_{0,i}$ based on the maximum reference excursion and a safety buffer.
For the proposed method, the safety circle radius was set as $k_{\text{safe}} = 2$, which is smaller than the constraint boundary to provide sufficient maneuvering space before reaching the constraint. The control gains were set as $\kappa_{1,i} = 0.5$ and $\kappa_{2,i} = 0.5$.
Increase $\kappa_{1,i}$
 in the inner-loop primarily to improve disturbance rejection and convergence $\kappa_{2,i}$
 in the outer-loop to shape the error dynamics. 
 The adaptation gain $\Gamma_{1,i} = 0.1$ determines the update speed of the outer-loop parameter estimate. 
 If the tracking error enters the soft zone too slowly, $\Gamma_{1,i}$ can be increased; if parameter oscillation is observed under measurement noise, $\Gamma_{1,i}$ should be decreased and a small leakage mechanism should be employed to maintain bounded estimates.
While the adaptive control parameters were configured as $\chi_i = 0.1$, $\sigma = 0.01$.
The leakage term $\sigma$ prevents parameter drift under disturbances.
Decrease it if tracking becomes biased.
And $\Gamma_{2,i} = \text{diag}(0.1, 0.1, 0.1)$.
The adaptation rate $\Gamma_{2,i}$ controls how fast the estimate reacts to uncertainty,
larger $\Gamma_{2,i}$ improves transient compensation but may amplify noise.
Fig. \ref{zblf} illustrates the trajectory performance of the USV using the control method proposed in this paper. The blue line represents the USV's trajectory. The system is governed by a zone-based control strategy:
When the USV remains within the inner safety circle (the green dashed line), no control input is needed, i.e., the controller is inactive.
Once the USV exits the safety circle but remains within the outer constraint circle (the red dashed line), the proposed controller activates to drive the system back to the desired region.
Throughout the entire process, the USV’s position is effectively restricted within the hard constraint boundary, demonstrating the method's capability to ensure constraint satisfaction while minimizing control effort in the soft-constrained zone.
Fig. \ref{blf} shows the trajectory using a traditional BLF control method with orange line \cite{tee2009barrier}: the conventional BLF controller specifies $V_{1,i}=\frac{1}{2} \ln \frac{k_{b_{1,i}}^2}{k_{b_{1,i}}^2-e_{1,i}^2}$. All modeling assumptions, regressors, filters, seed values, and the actuator lower bound are identical to AZBLC; the only change is the barrier design (classical BLF VS. zone-BLF). This makes the baseline reproducible and ensures that the reported performance improvements can be critically and fairly evaluated. 
The controller is always active, regardless of the USV’s proximity to the desired position.
This results in continuous actuation even when the vehicle operates in a relatively safe zone.
The trajectory stabilizes within the constrained region but lacks the efficiency and flexibility provided by the zone-based method in Fig. \ref{zblf}.
In Fig. \ref{15},  the Lyapunov function evolution under the proposed method with blue curve is compared to the conventional BLF-based method  with orange curve.
The conventional method exhibits a large initial Lyapunov energy, as shown in the magnified inset with peak value exceeding 2000, which indicates aggressive actuation at the beginning due to continuous control activity, even when the system is near the desired state.
In contrast, the proposed zone-based method activates control only when the state exceeds the soft constraint region, leading to multiple intermittent spikes in the Lyapunov function as the controller is triggered and deactivated based on system position.
Despite these transient peaks, the proposed approach ensures ultimate boundedness and energy efficiency, as the control effort is minimized when the system operates within the safe zone.
Over time, both methods achieve system stabilization, but the proposed method effectively balances control effort and constraint satisfaction, reducing unnecessary energy expenditure.
The instantaneous power is computed from the control force/moment
and the body-fixed velocity by summing the absolute mechanical
power contributions of each channel
$P(t) = |{\delta}_{u1}\,u(t)| + |{\delta}_{u2}\,\upsilon(t)| + |{\delta}_{u3}r(t)|.$
Accordingly, the energy consumption over $[0,T]$ is calculated as $E(T) = \int_0^T P(t)\,dt$.
In the top plot of Fig. \ref{Energy},
the orange curve represents the power usage of the conventional BLF-based method, which shows high initial power consumption and continues to exert non-zero control effort throughout the entire operation.
The blue curve corresponds to the proposed zone-based method, which only activates control intermittently when the system exits the soft constraint region. This results in significantly lower average power, with clear periods of near-zero control activity.
Insets highlight both the intense energy demand in the early stage for the conventional method 
In the bottom plot of Fig. \ref{Energy}, the cumulative energy consumption is drastically reduced in the proposed method with blue line compared to the conventional method with orange line.
The energy consumption of the conventional method is $1044.64J$, while the proposed method takes $41.13J$, which saves $96.06\%$ of energy than the conventional ones, highlighting the energy efficiency of the proposed zone-based control approach.
Figs. \ref{DPpos} report the DP performance of the USV under the same reference command and disturbance profile over a horizon of $0$--$200$~s. Fig.~6 illustrates the time histories of the earth-fixed position and heading $(x(t),y(t),\psi(t))$ together with the body-fixed velocities $(u(t),v(t),r(t))$. Compared with the conventional BLF-based controller, the proposed AZBLC scheme exhibits faster and smoother transients with reduced oscillations in the velocity channels, leading to improved convergence to the desired DP setpoint and enhanced disturbance attenuation. In particular, the proposed method achieves tighter regulation of $(x,y,\psi)$ while maintaining smaller velocity fluctuations, which is consistent with the energy-aware intermittent actuation mechanism.
Fig.~\ref{DPadaptive} further depicts the evolution of the adaptive parameter estimates $\hat{\theta}_{2,1}$--$\hat{\theta}_{2,3}$ under the proposed controller. The estimates remain bounded and adjust online in response to uncertainties/disturbances, indicating effective compensation of the unknown input/plant effects during the DP task. 
In top plot of the Fig. \ref{Error},
the proposed method (blue curve) shows that the tracking error
 remains within a bounded range but exhibits intermittent increases as the controller is selectively activated only when the system violates the soft constraint.
The conventional BLF method with orange curve maintains tight error suppression throughout the entire period, as the controller remains continuously active.
In bottom plot of the Fig. \ref{Error},
The conventional method again yields monotonically decreasing error with high initial overshoot, as seen in the zoomed inset.
In contrast, the proposed method produces spike-like error profiles, which correspond to the moments when the system exits the soft constraint zone and triggers the control action.
Despite the intermittent nature, the error always returns to an acceptable level, demonstrating boundedness and constraint satisfaction.
The left column of the Fig. \ref{input} shows the control inputs for the conventional BLF method with orange curves.
All exhibit continuous surge, sway, and yaw control activity over the full time horizon.
The inputs display high-frequency oscillations and require sustained control effort, reflecting the persistent activity of the conventional controller.
The right column of the Fig. \ref{input} displays the control inputs for the proposed zone-based method with blue curves.
The control inputs are activated only when the system state violates the soft constraint region.
These inputs are corresponding to the moments when corrective action is necessary.
Overall, the proposed method significantly reduces control activity, especially in terms of actuation duration and magnitude.

Overall, the BLF baseline uses identical modeling assumptions, regressors, filters, seed values, and actuator lower bound; only the barrier design is changed.
Cumulative energy is reduced from 1044.64 J with BLF to 41.13 J with proposed method, i.e., 96.06\% saving, with clear reduction in actuation duration.
The trajectory remains within the hard constraint boundary while the controller is inactive inside the inner safety circle and activates only when need.
The initial state starts inside the admissible set, otherwise recovery from outside requires an auxiliary recovery-then-barrier mechanism.
The linear-in-parameters representation is on a bounded operating region, 
unmodeled fast-varying hydrodynamics and extreme sea-state effects may introduce residual terms that can degrade performance.
The analysis assumes a conservative lower bound on the input effectiveness. Overly conservative bounds may slow convergence, while optimistic bounds may weaken safety guarantees under severe effectiveness drops.
If actuator saturation or extreme disturbances reduce effective control authority, strict constraint invariance may not be guaranteed. In such cases, the method should be combined with saturation-aware design.

\subsection{Comparisons with different $\kappa_{1,1}$ while fixing $\kappa_{1,2}$}
\begin{figure}[t]
\centering {\includegraphics[width=0.8\columnwidth]{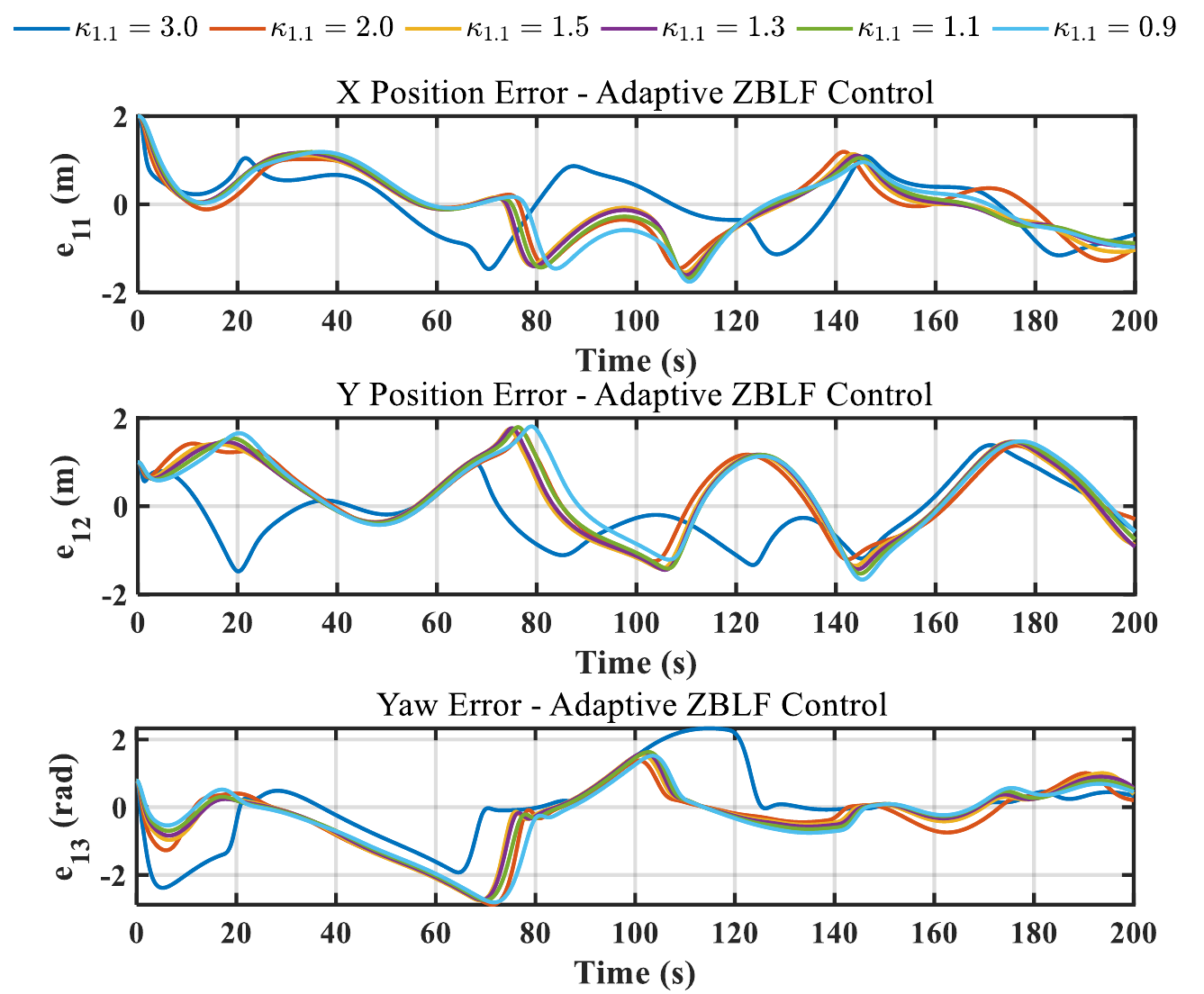}}
\caption{Tracking errors under 
$\kappa_{1,1}$ variation ($\kappa_{1,2}$=2).}\label{de}
\end{figure}

\begin{figure}[!t]
\centering{\includegraphics[width=0.8\columnwidth]{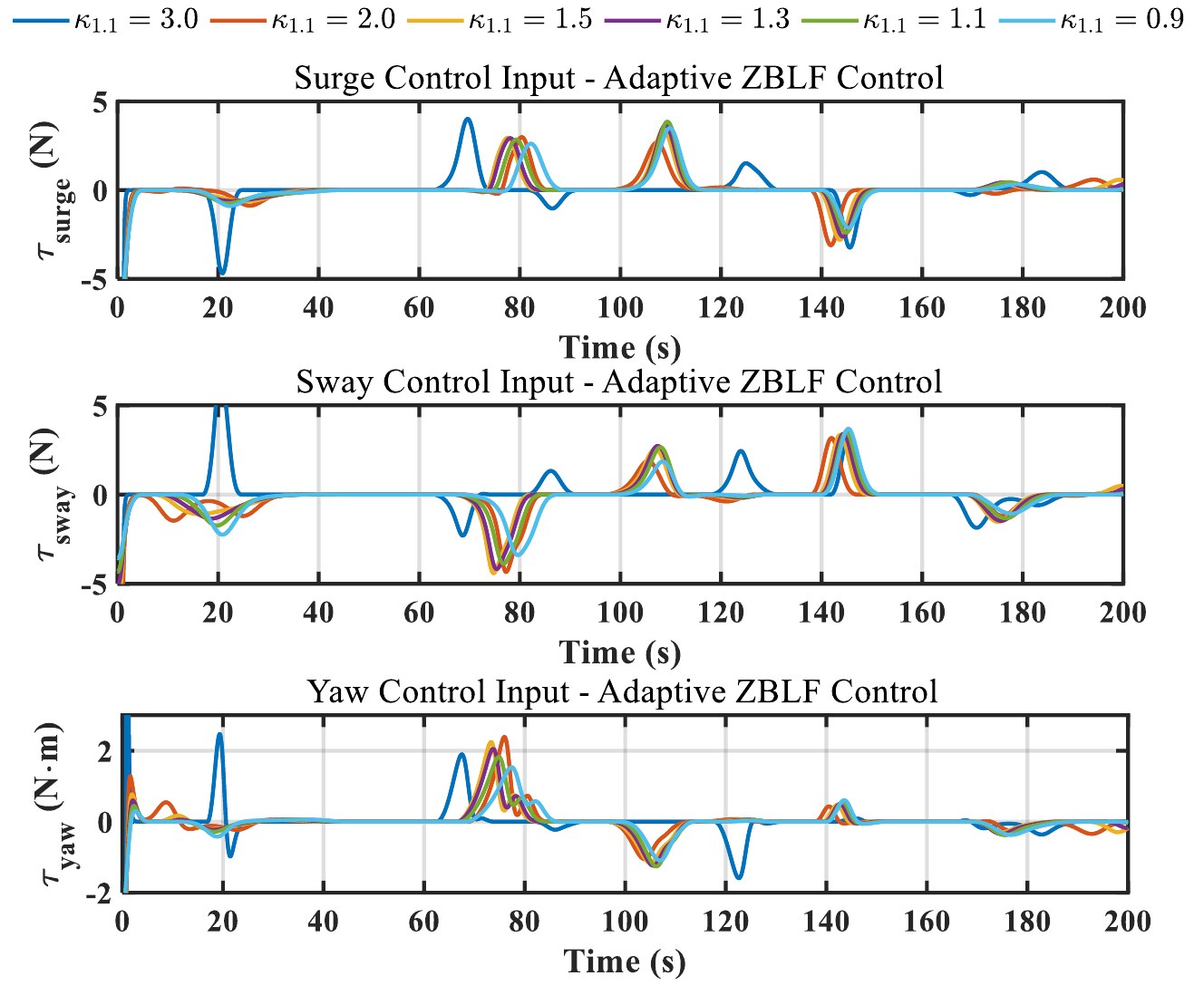}}
\caption{Actuator commands under 
$\kappa_{1,1}$ variation ($\kappa_{1,2}$=2).}\label{da}
\end{figure}

\begin{figure}[t]
\centering {\includegraphics[width=0.8\columnwidth]{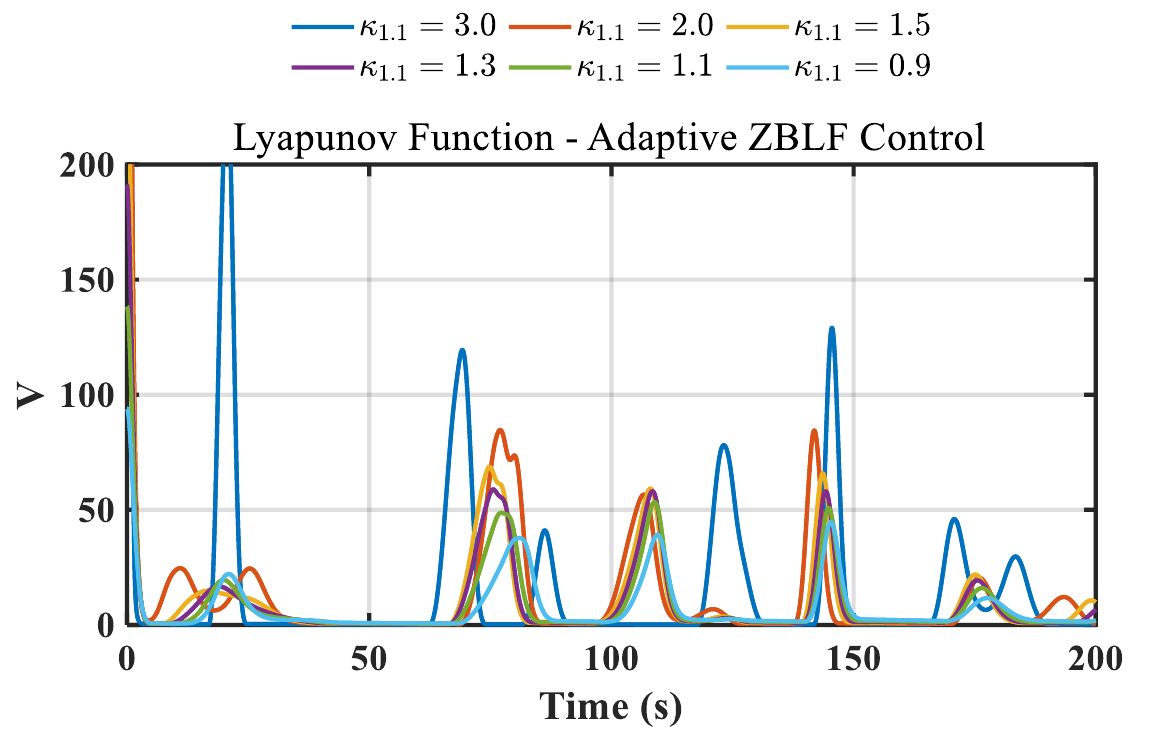}}
\caption{Lyapunov function under 
$\kappa_{1,1}$ variation ($\kappa_{1,2}$=2).}\label{dv}
\end{figure}

In Fig. \ref{de},
time histories of the outer-loop tracking errors under different $\kappa_{1,1}$.
 The curves illustrate how quickly the state enters the core zone and remains within the safety/constraint bounds.
 Larger 
$\kappa_{1,1}$
 produces a faster decay of $e_{1,1}$
 and a shorter time to reach the core zone.
Small overshoot/oscillation can appear for the largest $\kappa_{1,1}$
 due to stronger coupling and excitation of unmodeled dynamics.
With 
$\kappa_{1,1}=2$
fixed, the second channel responds mainly through cross-coupling, so its trends change more mildly.
$\kappa_{1,1}$
 scales the zBLF “restoring action” near the boundary: increasing it steepens the barrier gradient, accelerating recovery and reducing settling time. The trade-off is a higher propensity for transient ripples and sensitivity to noise. A moderate 
$\kappa_{1,1}$
 often balances speed and smoothness.
In Fig. \ref{da},
generalized forces and torques 
versus time for different 
$\kappa_{1,1}$. This quantifies transient peaks, steady operating level, and how the zone-gating affects effort.
Larger 
$\kappa_{1,1}$
yields higher transient peaks and greater short-term energy usage.
After the trajectory enters the core zone, the gated action drops markedly and the effort settles to a low level.
Very large 
$\kappa_{1,1}$
can drive actuation close to limits in the early transient.
A stronger outer-loop gain pushes $e_1$ down faster, which increases the inner-loop error $e_2$
and hence the demanded inputs. This improves responsiveness but raises instantaneous effort and potential wear. Practical tuning keeps 
$\kappa_{1,1}$
high enough for the required settling time yet below levels that risk actuator saturation or excessive energy draw.
In Fig. \ref{dv},
Evolution of the candidate Lyapunov function under the 
$\kappa_{1,1}$
sweep, indicating stability and convergence rate.
The Lyapunov value decreases monotonically for all cases and settles to a small neighborhood.
Larger 
$\kappa_{1,1}$
produces a steeper initial slope and shorter convergence time.
Minor kinks can coincide with transitions into the active zones, then smooth out as the state remains inside.
When the design inequality 
$\kappa_{1,1}>\bar c/k_{b_{1,1}}^2$is met, the zBLF derivative stays negative definite outside the core zone. Increasing 
$\kappa_{1,1}$
 enlarges the dissipation term, yielding faster Lyapunov decay and thus faster convergenceat the expense of higher transient effort.

\subsection{Trajectory tracking compared with FTSMC}
\begin{figure}[t]
\centering {\includegraphics[width=0.8\columnwidth]{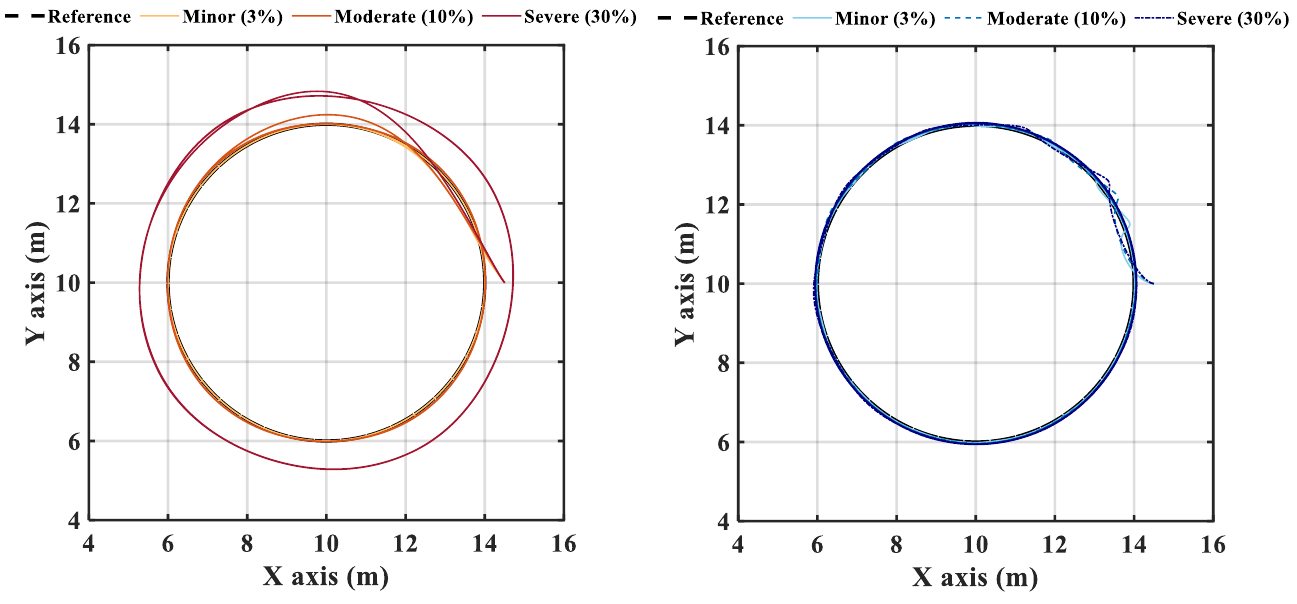}}
\caption{Trajectory tracking comparisons under model parameter perturbations}\label{Ttrajectory}
\end{figure}

\begin{figure}[t]
\centering {\includegraphics[width=0.8\columnwidth]{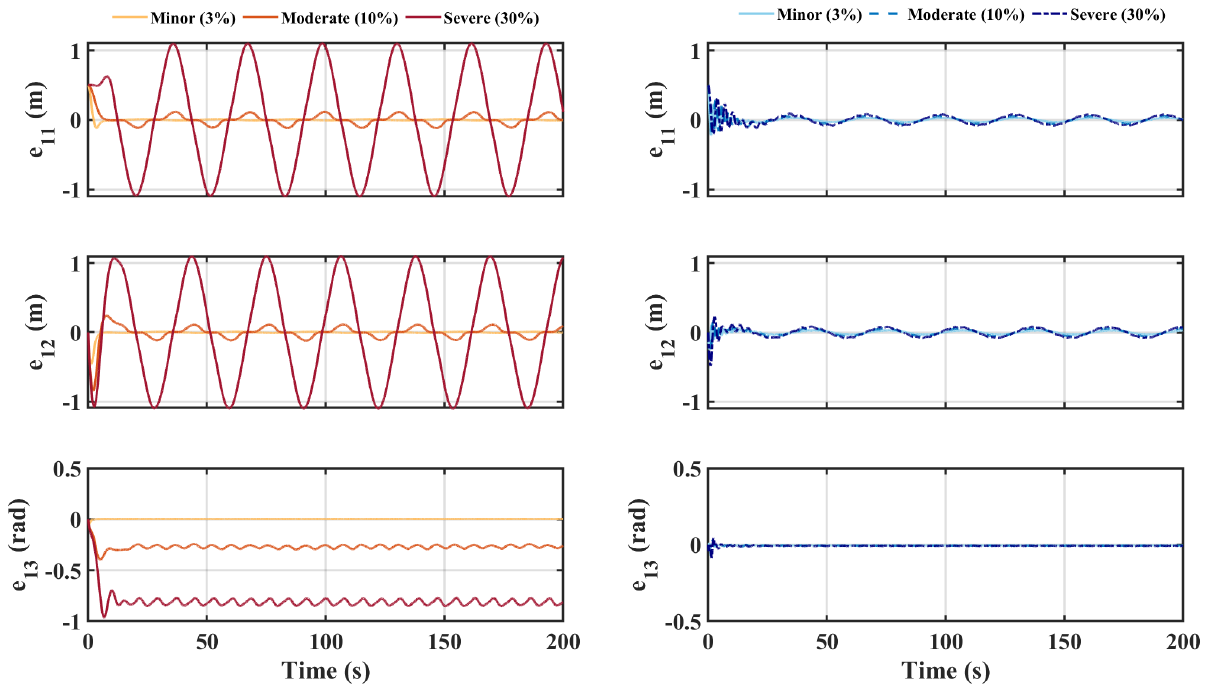}}
\caption{Position and velocity errors response comparisons}\label{PVerror}
\end{figure}

\begin{figure}[t]
\centering {\includegraphics[width=0.6\columnwidth]{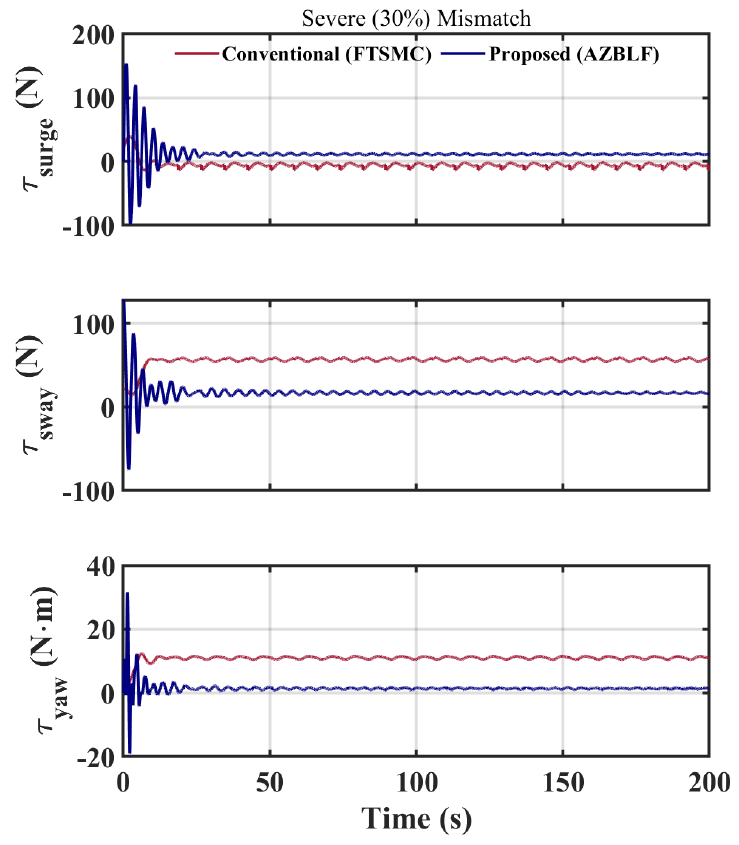}}
\caption{FTSMC vs. AZBLF control effort comparisons}\label{Tcontrol}
\end{figure}

\begin{figure}[t]
\centering {\includegraphics[width=0.6\columnwidth]{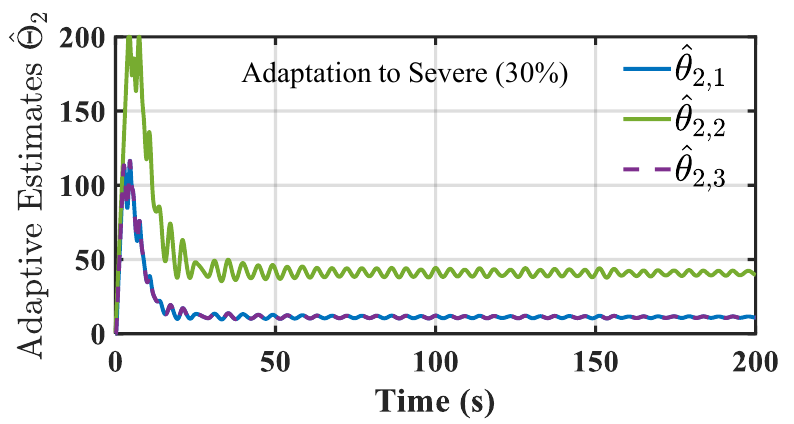}}
\caption{Adaptive parameters under severe parameter perturbations}\label{Tadatpive}
\end{figure}

To validate the effectiveness of the proposed method, a Finite-Time Sliding Mode Control (FTSMC) scheme is utilized as the benchmark. The kinematic control law $\alpha_i$ remains identical to the proposed algorithm for a fair comparison. The kinetic control law $\delta_{u,i}$ is designed based on the nominal model parameters as follows \cite{yu2002fast}:
\begin{align}
\delta_{u,i} &= {M_{ii}^0 \dot{\alpha}_i + C_{ii}^0(\nu_i) \nu_i + D_{ii}^0(\nu_i) \nu_i} + \delta_{sw,i} \label{eq:ftsmc_u} \\
\delta_{sw,i} &= - k_{1,i} e_{2,i} - k_{2,i} \lceil e_{2,i} \rfloor^{\gamma} - k_{3,i} \text{sgn}(e_{2,i}) \label{eq:ftsmc_sw}
\end{align}
where $M_{ii}^0$, $C_{ii}^0$, and $D_{ii}^0$ denote the nominal inertia, Coriolis, and damping parameters of the USV, respectively, which are fixed and distinct from the perturbed plant parameters used in the simulation. 
The control parameters for the FTSMC benchmark are chosen as follows: The fractional power is set to $\gamma = 3/5$.The linear decay gains are set to $k_{1,1} = k_{1,2} = 1.0, k_{1,3} = 2.0$.The finite-time convergence gains are set to $k_{2,i} = 0.5$ for $i=1,2,3$.The robust switching gains are set to $k_{3,1} = k_{3,2} = 0.2$ and $k_{3,3} = 0.1$.
The disturbance is modeled as
$\mathbf{D}(t_k)=0.5\,\mathbf{D}_{\eta}(t_k)+0.5\,\mathbf{D}_w(t_k)$, where
$\mathbf{D}_{\eta}(t)=[D_{\eta,u}(t)\;D_{\eta,v}(t)\;D_{\eta,r}(t)]^\top$ with
\begin{equation}
\begin{aligned}
D_{\eta,u}(t) &= 0.3\sin(0.1t)+0.2\sin(0.05t+1.0),\\
D_{\eta,v}(t) &= 0.5\sin(0.08t+0.5)+0.3\sin(0.12t+0.8),\\
D_{\eta,r}(t) &= 0.15\sin(0.07t+1.2)+0.1\sin(0.15t),
\end{aligned}
\end{equation}
and Gaussian disturbance $\mathbf{D}_w(t_k)=[2\xi_{4,k}\;3\xi_{5,k}\;\xi_{6,k}]^\top$, $\xi_{j,k}\sim\mathcal{N}(0,1)$.

Fig. \ref{Ttrajectory} shows the USV planar trajectory tracking performance under progressively increased model parameter perturbation including minor 3$\%$, moderate 10$\%$ and severe 30$\%$. The dashed curve denotes the reference path, while the colored curves correspond to different mismatch levels. The results indicate that the proposed method preserves stable tracking and remains within the prescribed operational constraint region even under severe mismatch, demonstrating robustness against nonlinear hydrodynamic variations.
Fig. \ref{PVerror} reports the time histories of the tracking errors. As the mismatch level increases, the conventional controller exhibits enlarged oscillations and slower decay, whereas the proposed AZBLF-based method maintains bounded errors with significantly reduced amplitude and faster convergence. In particular, the velocity regulation stays small and well-damped under the severe 30$\%$ mismatch case.
Fig. \ref{Tcontrol} compares the control inputs generalized forces and moments in surge, sway, and yaw channels under the severe 30$\%$ model parameter perturbation scenario. The proposed method produces smoother control actions with lower high-frequency oscillations than FTSMC, which is consistent with reduced chattering and improved implementability under actuator limitations.
Fig. \ref{Tadatpive} plots the evolution of the adaptive parameter estimates under the severe mismatch case. The estimates quickly adjust during the transient phase and then settle to bounded values, indicating effective online compensation of model uncertainties. This adaptive behavior explains the maintained tracking performance and reduced oscillations observed in Figs. 13–15.
 
\section{Conclusion}
This study presents an adaptive zone barrier Lyapunov control approach to address the challenge of uncertain control direction in vessel operations. By integrating the zBLF with an adaptive control law, the proposed method ensures vessel stability within a predefined operational zone while dynamically adjusting control parameters to compensate for unmodeled dynamics. Simulation results demonstrate that AZBLC effectively maintains vessel stability and maneuverability under uncertain control direction, outperforming conventional Lyapunov-based controllers in handling nonlinear hydrodynamic effects. The ability of AZBLC to enforce operational constraints while adapting to varying conditions makes it particularly suitable for dynamic positioning, towing, and multi-body marine interactions. The proposed framework provides a robust solution for improving vessel motion control, contributing to safer and more efficient maritime operations, particularly in offshore wind farm maintenance and transportation scenarios.
In future work, projection or saturation operators will be incorporated into the adaptive estimates to prevent parameter drift and enforce physically meaningful bounds.
Hybrid initialization or recovery strategies will be investigated to handle cases where the initial state starts outside the admissible set and to improve safety during abrupt effectiveness degradation. 
Finally, we plan to validate the method on hardware-in-the-loop and field experiments with real USVs under realistic wave–current disturbances with saturation-aware designs.

 \section{Acknowledgement}
 This work was supported by Enabling Future Systems for Offshore Wind Resources (ENFORCE) programme supported by A*STAR under its RIE 2025 Industry Alignment Fund (Grant No: M23M4a0067) and the National Natural Science Foundation of China (Grant No. 52405115).

\ifCLASSOPTIONcaptionsoff
  \newpage
\fi



%


\bibliographystyle{ieeetr}
\bibliography{ref}

\end{document}